\pdfoutput=1
\documentclass[aps,prb,twocolumn,superscriptaddress,floatfix,nofootinbib,raggedbottom]{revtex4-2}

\usepackage{amsmath,amssymb,bm,mathtools}
\usepackage{graphicx}
\usepackage{placeins}
\usepackage{hyperref}

\hypersetup{
 colorlinks=true,
 linkcolor=blue,
 citecolor=blue,
 urlcolor=blue,
 pdftitle={Charge-density-wave-induced Dzyaloshinskii--Moriya exchange in the presence of superconductivity},
 pdfauthor={Siqi Shao}
}
\makeatletter
\providecommand{\href@noop}[2]{#2}

\makeatother

\newcommand{\RBZ}{\mathrm{RBZ}}

\newcommand{\ii}{\mathrm{i}}

\begin{document}
\raggedbottom

\title{Charge-density-wave-induced Dzyaloshinskii--Moriya exchange in the presence of superconductivity}

\author{Siqi Shao}
\email{siqishaocmp@gmail.com}

\affiliation{Tsung-Dao Lee Institute,
Shanghai Jiao Tong University,
Shanghai 201210, China}

\affiliation{Department of Physics,
University of Cincinnati,
Cincinnati, Ohio 45221, USA}

\date{\today}

\begin{abstract}
Charge-density-wave (CDW) order couples magnetic modes
separated by its ordering wave vector, opening additional
channels of electron-mediated exchange.
We investigate the resulting Dzyaloshinskii--Moriya (DM)
exchange and its modification by coexisting singlet
superconductivity in a Rashba lattice model with
self-consistent superconducting and CDW order.
In the weak-CDW limit, the CDW-induced sideband DM exchange
is linear in the CDW amplitude, whereas the leading
correction to the diagonal channel is quadratic.
Superconductivity strongly suppresses the sideband exchange
while the CDW amplitude changes only modestly;
a comparison at fixed CDW amplitude identifies the direct
effect of pairing on electronic propagation as
the dominant mechanism.
At finite CDW amplitude, the sideband exchange reverses sign over a momentum--temperature region that is enlarged relative to the smaller negative region of the linear-CDW response.
Separating normal and anomalous propagation reveals opposing contributions, with the anomalous channel dominating inside the reversal window.
These results identify singlet pairing as a mechanism
for changing the strength and chiral preference of
CDW-mediated magnetic exchange while charge order
remains largely intact.
\end{abstract}

\maketitle

\section{Introduction}
\label{sec:introduction}

A charge-density wave (CDW) is a periodic modulation of the
electronic charge density. It reconstructs the electronic
bands by coupling states whose momenta differ by the CDW
ordering wave vector~\cite{Gruner1988,Chen2016}. Because
conduction electrons mediate the
Ruderman--Kittel--Kasuya--Yosida (RKKY) exchange between
localized magnetic moments, this reconstruction can modify
their exchange interaction~\cite{Ruderman1954,Kasuya1956,Yosida1957}. Recent theory shows that CDW order modifies the conventional exchange and couples magnetic Fourier components separated by the charge-ordering wave vector~\cite{Aoyama2025}. Charge order thus changes both the strength and the momentum structure of the interaction between localized spins.

Spin--orbit coupling (SOC) can give rise to an antisymmetric
Dzyaloshinskii--Moriya (DM) component of the electron-mediated
exchange between localized moments, as shown in
metals~\cite{Fert1980} and in systems with Rashba
SOC~\cite{Imamura2004}. The DM energy,
$\bm D_{ij}\cdot(\bm S_i\times\bm S_j)$, favors one direction
of spin rotation~\cite{Dzyaloshinsky1958,Moriya1960}
and can help stabilize chiral spin textures such as
skyrmions~\cite{Muhlbauer2009}. Its magnitude and sign depend on electric fields, the distance between magnetic moments, orbital occupation, and layer stacking~\cite{Dai2023,Zakeri2023,Zakeri2025}, while Green-function approaches describe its electronic origin beyond weak SOC~\cite{Hayakawa2023}. These results motivate examining the antisymmetric part of the magnetic mode coupling generated by a CDW in an electronic system with spin--orbit coupling.

Superconductivity (SC) and charge order can compete for the same electronic states while coexisting in suitable regimes~\cite{BilbroMcMillan1976,BalseiroFalicov1979}. Their interplay is widely studied in cuprates, transition-metal dichalcogenides, and kagome metals~\cite{Fradkin2015,Chang2012,Cho2018,Yu2021}. For CDW-induced magnetic exchange, pairing can act in two distinct ways: it can reduce the charge-modulation amplitude, or it can modify the electronic response that transmits exchange through a persisting CDW. This raises the question of how much of the change in CDW-induced magnetic exchange comes from changes in the CDW amplitude and how much comes from the direct effect of pairing on electronic propagation.

The effect of superconductivity on indirect exchange is described by the nonlocal spin susceptibility, including normal and anomalous propagation~\cite{AndersonSuhl1959,Kochelaev1979,Aristov1997}, and has been studied on superconducting topological-insulator surfaces~\cite{Zyuzin2014}. At fixed impurity separation, increasing the singlet pairing amplitude can also reverse the isotropic RKKY exchange, as demonstrated by second-order perturbation theory and density-matrix renormalization group (DMRG)~\cite{PlorinPotthoff2024}. Other mechanisms involve condensate-phase relaxation~\cite{Malshukov2018}, DM-type exchange from nonunitary triplet or mixed-parity pairing~\cite{Ouassou2024,Ouassou2025}, coupled chiral magnetic and pair-density-wave textures~\cite{Silaev2021}, and supercurrent-driven changes in indirect exchange~\cite{Sun2024}.

Here we address how singlet pairing modifies the CDW-induced coupling between magnetic momentum sectors in a spin--orbit-coupled host. Experiments on magnetic adatoms in CDW superconductors provide a concrete setting for this question: in $2H$-NbSe$_2$, charge order modulates Yu--Shiba--Rusinov (YSR) states~\cite{Liebhaber2020}, and manipulating CDW domains changes their hybridization~\cite{Rutten2025}. These observations motivate examining how coexisting charge order and superconductivity shape the antisymmetric exchange between localized moments.

To analyze this interplay microscopically, we formulate an eight-component folded Bogoliubov--de Gennes (BdG) description of a Rashba square lattice with self-consistent singlet superconductivity and a period-two stripe CDW. We isolate the weak-CDW scaling of diagonal and sideband DM channels, separate the direct electronic-propagation effect of pairing from CDW-amplitude relaxation via fixed-CDW comparisons, and contrast the linear-CDW triangle response against the exact finite-CDW coexistence calculation, showing how finite-CDW nonlinearity enlarges the momentum-selective sign-reversal region driven by anomalous propagation. Section~\ref{sec:main_model} introduces the interacting model, self-consistent background, and spin-response formalism; Sec.~\ref{sec:results} presents the numerical and analytical results; and Sec.~\ref{sec:discussion} discusses real-space implications and experimental outlook.

\section{Theoretical model and methods}
\label{sec:main_model}

\subsection{Interacting model and HS Hamiltonian}

We consider $H=H_0+H_{\rm SC}^{\rm int}+H_{\rm CDW}^{\rm int}+H_K$. The electronic kinetic term is $H_0=\sum_{\bm k}c_{\bm k}^\dagger h_0(\bm k)c_{\bm k}$, where $c_{\bm k}=(c_{\bm k\uparrow},c_{\bm k\downarrow})^T$ is a two-component spinor, with
\begin{equation}
h_0(\bm k)=\xi_{\bm k}\sigma_0+\alpha(\sin k_y\,\sigma_x-\sin k_x\,\sigma_y),
\label{eq:main_h0}
\end{equation}
where $\xi_{\bm k}=-2t(\cos k_x+\cos k_y)-\mu$
is the nearest-neighbor dispersion on a square lattice,
$t$ is the hopping amplitude, and $\mu$ is the chemical potential.
We set the lattice constant to unity. The two interaction channels retained in the low-energy theory are a uniform singlet pairing channel of the standard BCS type~\cite{Bardeen1957} and an effective attractive density interaction projected onto a commensurate stripe channel~\cite{Hoyer2018},
\begin{align}
&H_{\rm SC}^{\rm int}=-\frac{U}{N}
\sum_{\bm k,\bm k'}c^\dagger_{\bm k\uparrow}c^\dagger_{-\bm k\downarrow}
c_{-\bm k'\downarrow}c_{\bm k'\uparrow},\nonumber\\
&H_{\rm CDW}^{\rm int}=-\frac{g}{4N}
\Big[\sum_{\bm k,\sigma}
(c^\dagger_{\bm k+\bm Q_c,\sigma}c_{\bm k\sigma}+\mathrm{H.c.})\Big]^2.
\label{eq:main_interactions}
\end{align}
Here $\bm Q_c=(\pi,0)$, which provides a minimal two-sector stripe model that explicitly breaks lattice translation symmetry along $x$ and isolates sideband momentum transfer parallel to the ordering wave vector. The attractive coupling strengths are $U\equiv U_{\rm SC}>0$ for singlet pairing and $g\equiv g_{\rm CDW}>0$ for the CDW channel. The CDW bilinear in Eq.~\eqref{eq:main_interactions} is summed over the reduced Brillouin zone (RBZ) of the period-two CDW, counting each pair of folded sectors once. Throughout the folded-zone formulation, $\bm k\in\RBZ$ is implicit in momentum sums, whereas unfolded kinetic, pairing, and Fourier-transform sums run over the original Brillouin zone (BZ). The charge particle--hole interaction is restricted here to the real period-two mode.

The standard Hubbard--Stratonovich (HS) construction~\cite{AltlandSimons2010} introduces a singlet pairing field $\Delta_{\rm SC}$ and a CDW field $\Delta_{\rm CDW}$. The pairing order parameter is restricted to the singlet channel; Rashba SOC can nevertheless generate triplet components of the anomalous Green function~\cite{GorkovRashba2001}. At fixed fields the electronic Hamiltonian is quadratic. For $2\bm Q_c$ a reciprocal-lattice vector, we use the two-sector Nambu spinor $\Phi_{\bm k}=(c_{\bm k},c^\dagger_{-\bm k},
 c_{\bm k+\bm Q_c},c^\dagger_{-\bm k-\bm Q_c})^T$. Here $\Phi_{\bm k}$ denotes an eight-component column, with the two spin components of each listed block stacked in the indicated order. The matrix ordering is folded sector $\otimes$ Nambu $\otimes$ spin, denoted by $\lambda\otimes\tau\otimes\sigma$. The HS Hamiltonian reads
\begin{equation}
H_{\rm HS}=\frac12\sum_{\bm k}\Phi_{\bm k}^\dagger
\mathcal H_8(\bm k)\Phi_{\bm k}+N\left(\frac{|\Delta_{\rm SC}|^2}{U}+
\frac{\Delta_{\rm CDW}^2}{g}\right).
\label{eq:main_HHS}
\end{equation}
An additive constant independent of the SC and CDW order parameters has been omitted.
Writing $\bm k_a=\bm k+a\bm Q_c$ for $a=0,1$, we have
\begin{align}
H_a(\bm k)&=\begin{pmatrix}
h_0(\bm k_a)&\ii\Delta_{\rm SC}\sigma_y\\
-\ii\Delta_{\rm SC}^*\sigma_y&-h_0^T(-\bm k_a)
\end{pmatrix}_{\tau},\nonumber\\
\mathcal H_8(\bm k)&=\begin{pmatrix}
H_0(\bm k)&\Delta_{\rm CDW}\tau_z\otimes\sigma_0\\
\Delta_{\rm CDW}\tau_z\otimes\sigma_0&H_1(\bm k)
\end{pmatrix}_{\lambda}.
\label{eq:main_H8}
\end{align}
The HS decoupling and explicit matrix are detailed in Appendix~\ref{app:dm_free_energy}. The Pauli matrices $\lambda_i$, $\tau_i$, and $\sigma_i$ act in folded-sector, Nambu, and spin space. We choose a positive folded matrix element for positive
$\Delta_{\rm CDW}$. For $\bm Q_c=(\pi,0)$, the CDW modulation
is proportional to $\Delta_{\rm CDW}\cos(\bm Q_c\cdot\bm R_i)
=\Delta_{\rm CDW}(-1)^{i_x}$, so translating it by one lattice
site along $x$ reverses the sign of $\Delta_{\rm CDW}$.

\subsection{Self-consistent SC--CDW background}
\label{sec:main_selfconsistent}

To determine the equilibrium electronic background, we integrate out the fermions in the static HS action and perform the Matsubara sum (Appendix~\ref{app:microscopic_functional}). The resulting thermodynamic potential is
\begin{equation}
\frac{\Omega}{N}
=\frac{|\Delta_{\rm SC}|^2}{U}
+\frac{\Delta_{\rm CDW}^2}{g}-\frac{T}{N}\sum_{\bm k}\sum_{m=1}^{4}
\ln\!\left[2\cosh\!\left(\frac{E_{m\bm k}}{2T}\right)\right],
\label{eq:main_exact_Omega}
\end{equation}
where $E_{m\bm k}>0$ ($m=1,\ldots,4$) are the positive eigenenergies of $\mathcal H_8(\bm k)$. Their negative-energy partners are included through $\omega_n^2+E_{m\bm k}^2$, and terms independent of $\Delta_{\rm SC}$ and $\Delta_{\rm CDW}$ are omitted. The stationarity conditions for the two order parameters are
\begin{align}
\frac{2\Delta_{\rm SC}}{U}
&=\frac{1}{2N}\sum_{\bm k,m}
\tanh\frac{E_{m\bm k}}{2T}\,
\frac{\partial E_{m\bm k}}{\partial\Delta_{\rm SC}},
\nonumber \\
\frac{2\Delta_{\rm CDW}}{g}
&=\frac{1}{2N}\sum_{\bm k,m}
\tanh\frac{E_{m\bm k}}{2T}\,
\frac{\partial E_{m\bm k}}{\partial\Delta_{\rm CDW}}.
\label{eq:main_saddle_conditions}
\end{align}
At each temperature we minimize Eq.~\eqref{eq:main_exact_Omega} directly to obtain the equilibrium SC and CDW amplitudes. The superconducting onset denotes the mean-field pairing onset of the static HS saddle; phase fluctuations and the Berezinskii--Kosterlitz--Thouless transition are outside the scope of this calculation.

\subsection{Magnetic response and DM channels}
The localized moments couple to the conduction-electron
spin density through the Kondo exchange,
\begin{equation}
H_K=J_K\sum_i\bm S_i\cdot\bm s_i,
\label{eq:main_HK}
\end{equation}
where $\bm s_i=\frac12c_i^\dagger\bm\sigma c_i$ is the electronic spin density and $\bm S_i$ is the localized spin at site $i$.
Here $c_i=(c_{i\uparrow},c_{i\downarrow})^T$ and
$\bm\sigma=(\sigma_x,\sigma_y,\sigma_z)$ is the vector
of Pauli matrices acting in spin space. We focus on external magnetic wave vectors parallel to the stripe ordering vector, $\bm q=q_x\hat{\bm x}$ (with $\bm k+q_x\equiv \bm k+q_x\hat{\bm x}$), where Rashba SOC selects the $y$-directed DM component. Expanding the electronic free energy to second order
in $J_K$ gives the interaction between magnetic moments
(see Appendix~\ref{app:dm_free_energy} for the cumulant
derivation):
\begin{align}
F_{\rm spin}^{(2)}
=-\frac{J_K^2}{2N}\sum_{q_x,\mu,\nu,a,b}
S_{-q_\mu}^a\Pi_{ab}^{\mu\nu}(q_x)S_{q_\nu}^b,
\label{eq:F2_comm_main}
\end{align}
where $q_\mu=q_x+\mu Q_c$ and $\mu,\nu=0,1$ label the
two magnetic momentum sectors. The static spin kernel is
\begin{equation}
\Pi_{ab}^{\mu\nu}(q_x)
=-\frac{T}{8N}\sum_{\bm k,\omega_n}
\operatorname{Tr}\left[
\Gamma_b^{(\nu)}\mathcal G_{\bm k+q_x}
\Gamma_a^{(\mu)}\mathcal G_{\bm k}\right],
\label{eq:Pi_munu_main}
\end{equation}
with $\mathcal G_{\bm k}=(\ii\omega_n-\mathcal H_8(\bm k))^{-1}$
and folded spin vertices
$\Gamma_a^{(0)}=\lambda_0\otimes\Sigma_a$,
$\Gamma_a^{(1)}=\lambda_x\otimes\Sigma_a$, and
$\Sigma_a=\operatorname{diag}(\sigma_a,-\sigma_a^T)$.
The prefactor $1/8$ follows from the physical spin definition
$\bm s_i=\frac12c_i^\dagger\bm\sigma c_i$ and the removal
of particle--hole double counting in the Nambu representation,
as derived in Appendix~\ref{app:dm_free_energy}.
In Eq.~\eqref{eq:F2_comm_main}, the sector-diagonal ($\mu=\nu$, i.e., $00/11$) terms describe exchange within each magnetic momentum sector, whereas the off-diagonal ($\mu\neq\nu$, i.e., $01/10$) terms transfer the CDW ordering momentum $\bm Q_c$ between magnetic modes, defining the sideband channel.
The antisymmetric $xz/zx$ part gives the $y$-directed DM free energy,
\begin{equation}
F_{\rm DM}^{(2)}
=\frac{\ii}{N}\sum_{q_x\in\RBZ,\mu,\nu}
D_y^{\mu\nu}(q_x)
[\bm S_{-q_\mu}\times\bm S_{q_\nu}]_y,
\label{eq:FDM_four_main}
\end{equation}
where
\begin{equation}
D_y^{\mu\nu}(q_x)=-\frac{\ii J_K^2}{4}
[\Pi_{xz}^{\mu\nu}(q_x)-\Pi_{zx}^{\mu\nu}(q_x)].
\label{eq:Dymunu_main}
\end{equation}
Substituting the bubble gives a direct expression for the exchange:
\begin{equation}
D_y^{\mu\nu}(q_x)
=\frac{\ii J_K^2T}{32N}\!\sum_{\bm k,\omega_n}
\Big\{\operatorname{Tr}\!\big[
\Gamma_z^{(\nu)}\mathcal G_{\bm k+q_x}
\Gamma_x^{(\mu)}\mathcal G_{\bm k}\big]\!-(x\leftrightarrow z)\Big\}.
\label{eq:main_D_trace}
\end{equation}
The bubble contractions and folded-sector diagrams are given in Appendix~\ref{app:dm_free_energy}. For numerical evaluation, diagonalize $\mathcal H_8(\bm k)|u_{n\bm k}\rangle=E_{n\bm k}|u_{n\bm k}\rangle$ and perform the Matsubara sum to obtain
\begin{widetext}
\begin{equation}
D_y^{\mu\nu}(q_x)
=\frac{\ii J_K^2}{32N}\sum_{\bm k}\sum_{m,n}
\frac{f(E_{m,\bm k+q_x})-f(E_{n\bm k})}
{E_{m,\bm k+q_x}-E_{n\bm k}}\Big[
\langle u_{n\bm k}|\Gamma_z^{(\nu)}|u_{m,\bm k+q_x}\rangle
\langle u_{m,\bm k+q_x}|\Gamma_x^{(\mu)}|u_{n\bm k}\rangle-(x\leftrightarrow z)\Big].
\label{eq:main_D_band}
\end{equation}
\end{widetext}
Here $m,n$ run over all eight BdG bands, including both energy signs. The Fermi function is $f(E)=(e^{\beta E}+1)^{-1}$, where $\beta=1/T$ is the inverse temperature. The SC and CDW fields enter through the BdG eigensystem, and temperature enters additionally through the Fermi function. The expression is derived in Appendix~\ref{app:dm_free_energy}.

The folded amplitudes satisfy
$D_y^{10}(q_x)=[D_y^{01}(q_x)]^*=D_y^{01}(q_x), D_y^{11}(q_x)=D_y^{00}(q_x+Q_c)$.
These relations follow from Hermiticity, the reality property, and momentum relabeling (Appendix~\ref{app:dm_free_energy}). We use the representative diagonal and sideband amplitudes
\begin{equation}
D_y^{(0)}(q_x)\equiv D_y^{00}(q_x),\qquad
D_y^{(1)}(q_x)\equiv D_y^{01}(q_x).
\label{eq:main_D_channels}
\end{equation}

Without SOC, spin-rotation symmetry gives $\Pi_{ab}^{\mu\nu}=\delta_{ab}\Pi^{\mu\nu}$ and $D_y^{\mu\nu}=0$. Thus, SOC enables the DM exchange, while CDW supplies the momentum transfer of the sideband channel.

Throughout the following calculations, we choose a representative Rashba-metal parameter set $\mu=-2t$ and $\alpha=0.55t$, with the DM normalization in Eq.~\eqref{eq:Dymunu_main} at $J_K=1$. For the self-consistent coexistence calculations, we fix $U=2.19t$ and $g=6.22t$, which yield normal-state instability temperatures $T_{\rm CDW}^{(0)}=0.20t$ and $T_{\rm SC}^{(0)}=0.08t$ (Appendix~\ref{app:microscopic_functional}). This hierarchy ($T_{\rm CDW}^{(0)}>T_{\rm SC}^{(0)}$) models the typical regime of CDW superconductors such as $2H$-NbSe$_2$, where charge order develops first upon cooling and superconductivity subsequently emerges inside the CDW phase. All temperature scans are performed at fixed chemical potential in the grand-canonical ensemble. The main-text momentum sums are evaluated using the frequency-summed band expression on a $96\times192$ electronic momentum grid in the RBZ (corresponding to a $192\times192$ lattice).

\section{Results}
\label{sec:results}

\subsection{CDW generation of sideband DM}
\label{sec:main_cdw}

The diagonal and sideband DM amplitudes follow by performing the folded-sector trace in Eq.~\eqref{eq:main_D_trace}. Writing $\bar a=1-a$ for $a=0,1$ and $k^+=k+q_x$, we obtain
\begin{widetext}
\begin{align}
D_y^{(0)}=\frac{\ii J_K^2T}{32N}\sum_{k,a}\operatorname{tr}\Big[
\Sigma_xG_{aa,k}\Sigma_zG_{aa,k^+}
+\Sigma_xG_{a\bar a,k}\Sigma_zG_{\bar aa,k^+}
-(x\leftrightarrow z)\Big],\nonumber\\
D_y^{(1)}=\frac{\ii J_K^2T}{32N}\sum_{k,a}\operatorname{tr}\Big[
\Sigma_xG_{aa,k}\Sigma_zG_{\bar aa,k^+}
+\Sigma_xG_{a\bar a,k}\Sigma_zG_{aa,k^+}
-(x\leftrightarrow z)\Big].
\label{eq:main_D1_blocks}
\end{align}
\end{widetext}
Here $\sum_k$ includes momentum and Matsubara-frequency sums, $G_{ab}$ are the $4\times4$ blocks of $\mathcal G$, and $\operatorname{tr}$ acts on Nambu--spin space. The sector contractions and corresponding diagrams are detailed in Appendix~\ref{app:weak_CDW_blocks}.

For weak CDW, the sector-diagonal propagators are even in $\Delta_{\rm CDW}$, whereas the sector-off-diagonal propagators are odd (Appendix~\ref{app:weak_CDW_blocks}). Consequently, the leading diagonal correction is quadratic, while the sideband DM exchange is linear to leading order, $D_y^{(1)}=\Delta_{\rm CDW}c_1+O(\Delta_{\rm CDW}^3)$. The coefficient $c_1$ is the three-propagator contraction derived in Appendix~\ref{app:c1_triangle_derivation}.

\begin{figure}[t]
\centering
\includegraphics[width=\columnwidth]{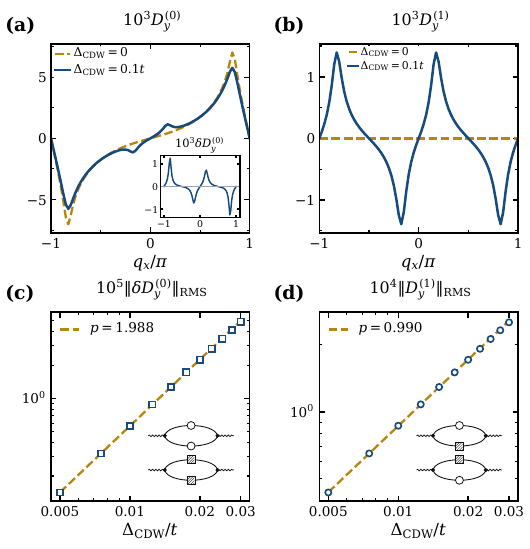}
\caption{CDW generation of sideband DM at $\Delta_{\rm SC}=0$ and $T=0.04t$. (a,b) Diagonal and sideband amplitudes for $\Delta_{\rm CDW}=0$ and $0.1t$; the inset in (a) resolves the diagonal correction. (c,d) RMS diagonal correction and sideband amplitude versus weak CDW amplitude, with power-law fits close to quadratic and linear scaling, respectively. In the bubble insets of (c,d), circles and squares denote sector-diagonal and sector-off-diagonal propagator blocks,
respectively.}
\label{fig:main_channels}
\end{figure}

With $\Delta_{\rm SC}=0$, we compute the diagonal and sideband
DM amplitudes from the full band sum in Eq.~\eqref{eq:main_D_band}
at $T=0.04t$, as shown in Fig.~\ref{fig:main_channels}.
Panel (a) shows how the CDW modifies the momentum dependence
of the diagonal DM exchange already present without charge
order, whereas panel (b) shows the sideband DM channel
induced by the CDW.
Panels (c,d) test the weak-CDW scaling laws using the
root-mean-square (RMS) amplitudes
$\sqrt{\langle[\delta D_y^{(0)}(q_x)]^2\rangle_{q_x}}$
and $\sqrt{\langle[D_y^{(1)}(q_x)]^2\rangle_{q_x}}$,
respectively. Here
$\delta D_y^{(0)}(q_x)
=D_y^{(0)}(q_x;\Delta_{\rm CDW})-D_y^{(0)}(q_x;0)$,
and $\langle\cdots\rangle_{q_x}$ denotes an average
over the sampled external momenta.
The fitted exponents, $1.99$ and $0.99$, agree with
the quadratic diagonal correction and linear sideband
generation predicted by the weak-CDW expansion.
We next examine how superconductivity modifies
the CDW-induced sideband DM exchange.

\subsection{Superconducting reconstruction of sideband DM}
\label{sec:main_twoeffects}

\begin{figure}[b]
\centering
\includegraphics[width=\columnwidth]{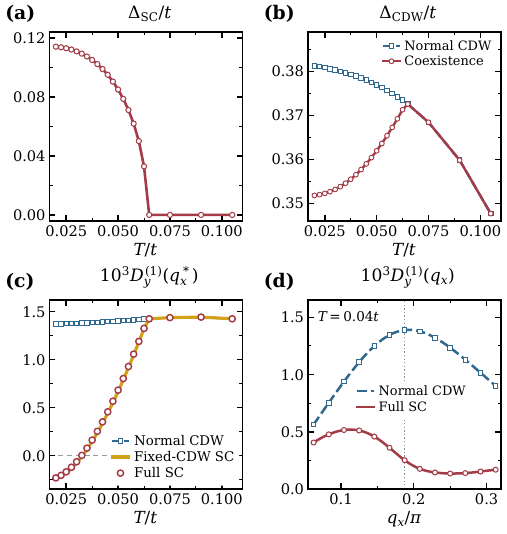}
\caption{Self-consistent SC reconstruction of sideband DM. (a) SC gap and (b) constrained normal-CDW and coexistence amplitudes. (c) DM at $q_x^*/\pi=3/16$ for the normal-CDW reference, full SC coexistence state, and SC at fixed normal-CDW amplitude. (d) Normal-CDW and full SC momentum profiles at $T=0.04t$. The representative momentum $q_x^*$ lies near the broad normal-CDW maximum and is marked by the dotted line in (d).}
\label{fig:main_competition}
\end{figure}

Minimizing Eq.~\eqref{eq:main_exact_Omega} across temperature first produces CDW order and then a superconducting coexistence state, as shown in Fig.~\ref{fig:main_competition}(a,b). At $T=0.04t$, pairing reduces the CDW amplitude by only $5.9\%$ relative to the constrained normal-CDW solution, obtained by minimizing the same potential with the SC field set to zero.

To distinguish the direct effect of superconducting pairing on
the sideband DM exchange from the effect of the accompanying
change in the CDW amplitude, we compare three backgrounds: the constrained
normal-CDW saddle, the full coexistence saddle, and the
coexistence SC gap with the CDW amplitude held at its
constrained normal value. Figure~\ref{fig:main_competition}(c) compares the sideband
DM exchange at $q_x^*/\pi=3/16$, near the broad normal-CDW
maximum in panel (d). At $T=0.04t$, the sideband DM amplitude is suppressed
by $81.8\%$ in the coexistence state and by $83.0\%$ at fixed
CDW amplitude, relative to the constrained normal-CDW reference.
Allowing the CDW amplitude to relax weakens
the suppression by about one percentage point. The large reduction therefore
originates predominantly from the direct effect of pairing
on the electronic contribution to the DM exchange.

Upon further cooling below $T_D\simeq 0.0324t$, the sideband DM exchange at $q_x^*$ reverses sign in both
superconducting calculations, while the constrained normal-CDW
reference remains positive [Fig.~\ref{fig:main_competition}(c)].
The fixed-CDW comparison thus shows that pairing alone can drive
the reversal at this momentum. We next examine the momentum
dependence of the reversal in the self-consistent coexistence state.

\subsection{Nonlinear, momentum-selective sign reversal}
\label{sec:main_reversal}

We evaluate the finite-CDW sideband exchange $D_{\rm full}$
from Eq.~\eqref{eq:main_D_band}, with both order parameters set
to their self-consistent coexistence values.
To assess the role of higher-order CDW terms, we compare this
result with $D_{\rm lin}=\Delta_{\rm CDW}c_1$, using the
coexistence CDW amplitude as the prefactor. We evaluate $c_1$
at zero CDW amplitude with the SC gap held at its coexistence
value,
$c_1(q_x;\Delta_{\rm SC},T)
=\left.\partial D_y^{(1)}(q_x)/\partial\Delta_{\rm CDW}
\right|_{\Delta_{\rm CDW}=0}$.

\begin{figure}[!htbp]
\centering
\includegraphics[width=\columnwidth]{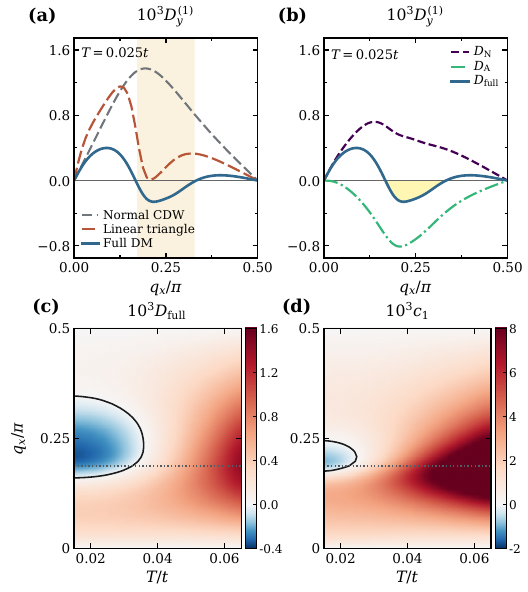}
\caption{Momentum-selective sign reversal of the sideband DM exchange. (a) $D_{\rm full}$, the linear-CDW prediction $D_{\rm lin}$, and the self-consistent normal-CDW reference at $T=0.025t$. Shading marks $D_{\rm full}<0<D_{\rm lin}$. (b) Normal and anomalous contributions at the same coexistence saddle, with $D_{\rm full}=D_{\rm N}+D_{\rm A}$. Shading marks $D_{\rm full}<0$. (c,d) Maps of $10^3D_{\rm full}$ and $10^3c_1$ at the coexistence SC gap. Black contours and white in the color scale mark zero. Dotted lines mark $q_x^*/\pi=3/16$.}
\label{fig:main_momentum_reversal}
\end{figure}

At $T=0.025t$, Fig.~\ref{fig:main_momentum_reversal}(a)
compares these responses on the same DM scale.
In the shaded interval near $q_x/\pi=1/4$, $D_{\rm full}$ is negative, while the linear-CDW
prediction and the normal-CDW reference remain positive.

To identify what drives this reversal at finite CDW amplitude, we project the complete coexistence propagator $\mathcal G_{\bm k}=\mathcal G_{{\rm N},\bm k}+\mathcal G_{{\rm A},\bm k}$ onto its Nambu-diagonal (normal) and Nambu-off-diagonal (anomalous) parts, decomposing the sideband exchange into $D_{\rm full}=D_{\rm N}+D_{\rm A}$ with
\begin{equation}
D_{\alpha}(q_x)
=\frac{\ii J_K^2 T}{32N}\sum_{\bm k,\omega_n}
\operatorname{Tr}\Big[
\Gamma_z^{(1)}\mathcal G_{\alpha,\bm k+q_x}
\Gamma_x^{(0)}\mathcal G_{\alpha,\bm k}
-(x\leftrightarrow z)\Big],
\label{eq:main_DN_DA}
\end{equation}
for $\alpha={\rm N},{\rm A}$ (Appendix~\ref{app:c1_exact_resummation}).
In Fig.~\ref{fig:main_momentum_reversal}(b), the two channels carry opposite signs ($D_{\rm N}>0$ and $D_{\rm A}<0$), and over $0.167<q_x/\pi<0.332$ the anomalous magnitude exceeds the normal one ($|D_{\rm A}|>D_{\rm N}$), turning the total exchange negative.

Mapping $D_{\rm full}$ across momentum and temperature along the coexistence trajectory [Fig.~\ref{fig:main_momentum_reversal}(c)] shows that this sign-reversed regime forms a finite pocket in the $(q_x,T)$ plane, with $D_{\rm full}$ crossing zero at $q_x^*$ near $T_D=0.0324t$. By contrast, the linear-CDW triangle coefficient $c_1$ evaluated at the same coexistence SC gap [Fig.~\ref{fig:main_momentum_reversal}(d)]—obtained by inserting a single CDW vertex $\Lambda_{\rm CDW}=\lambda_x\otimes\tau_z\otimes\sigma_0$ onto either propagator line of the zero-CDW superconducting bubble (Fig.~\ref{fig:app_c1_triangle} and Appendix~\ref{app:c1_triangle_derivation})—exhibits a noticeably smaller negative region and fails to capture the zero contour of $D_{\rm full}$, underscoring the role of higher-order CDW contributions at finite amplitude.

\begin{figure}[t]
\centering
\includegraphics[width=\columnwidth]{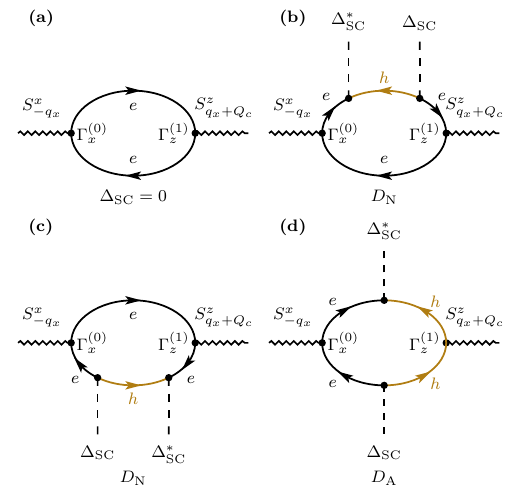}
\caption{Pairing processes in the CDW sideband spin-response
bubble. All panels retain finite CDW and Rashba SOC.
(a) Bubble without superconductivity. (b,c) Two pairing
insertions on the same line correct normal propagation.
(d) One insertion on each line gives anomalous propagation.
Panels (b--d) show the leading $|\Delta_{\rm SC}|^2$ processes.
Wavy legs denote the magnetic fields $S^x_{-q_x}$ and
$S^z_{q_x+Q_c}$, and dashed legs denote pairing insertions.
Black ($e$) and dark-gold ($h$) segments denote the electron
and hole sectors, respectively.}
\label{fig:main_sc_bubble}
\end{figure}

Figure~\ref{fig:main_sc_bubble} shows the leading pairing
processes behind the normal and anomalous contributions in
Fig.~\ref{fig:main_momentum_reversal}(b). At fixed CDW amplitude,
each pairing insertion switches between the electron and hole
sectors. Two insertions on the same line take an electron into
the hole sector and back to the electron sector, correcting normal propagation
[panels (b,c)]. One insertion on each line gives two anomalous
propagators [panel (d)].

In the processes shown in panels (b,c), both magnetic vertices
act on electron segments. In panel (d), one vertex acts on a
hole segment and carries the spin matrix $-\sigma_a^T$.
In the transition-amplitude representation, the normal bubble
contains the separate electron and hole contributions, while the
anomalous bubble contains their interference terms. The minus
signs in these cross terms come from the hole vertex
(Appendix~\ref{app:sc_bubble_derivation}).

\begin{figure}[tbp]
\centering
\includegraphics[width=\columnwidth]{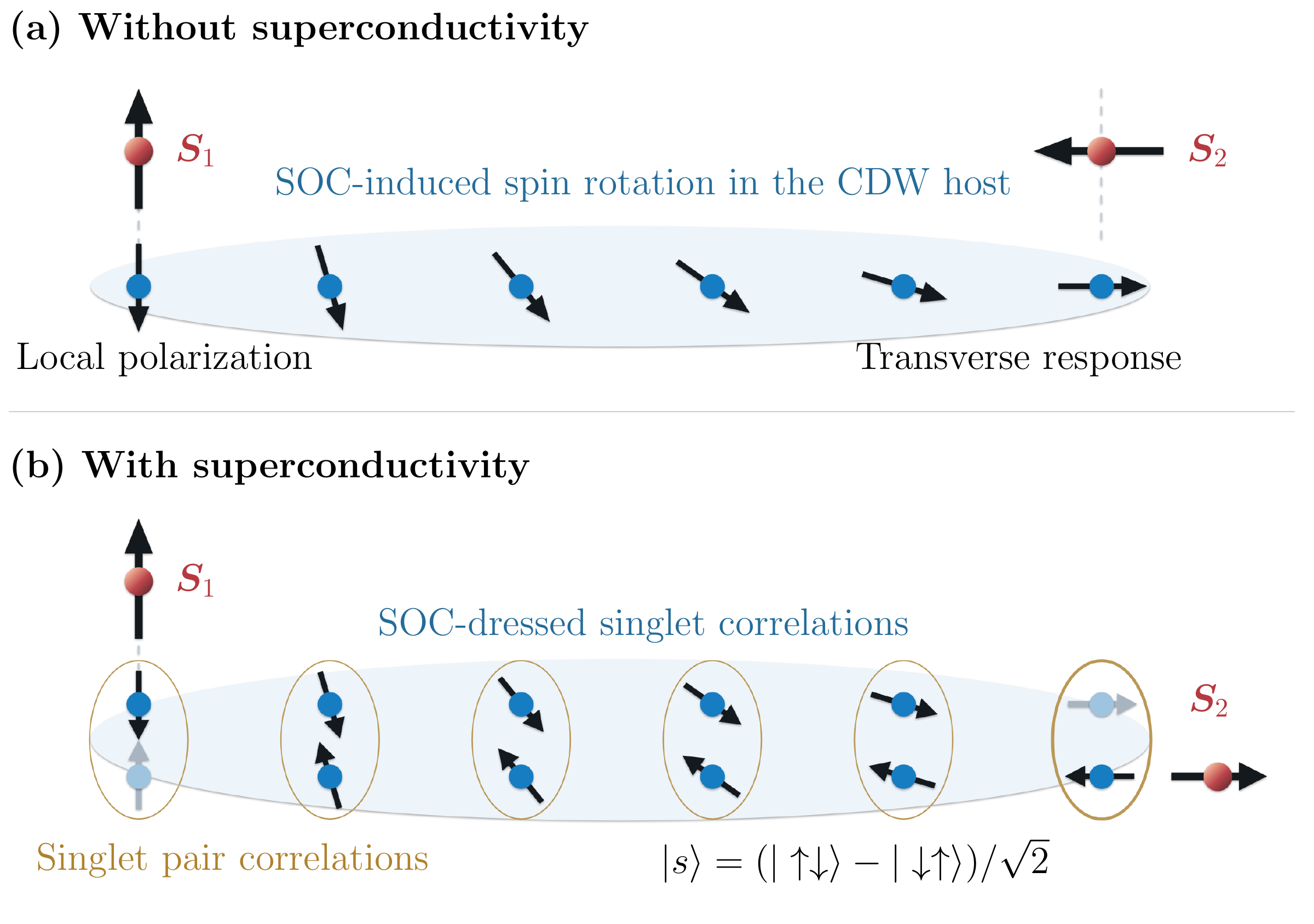}
\caption{Physical picture of the
pairing-induced reversal of CDW-mediated DM exchange.
(a) Without SC, $\bm S_1\parallel+z$ polarizes nearby
electrons along $-z$. SOC rotates this polarization toward
$+x$ at the second moment. Antiferromagnetic Kondo coupling
($J_K>0$) then favors $\bm S_2\parallel-x$.
(b) Singlet pairing correlates the polarized electrons
with opposite-spin partners (ellipses). At the right
endpoint, the partner points along $-x$, so its coupling
to $\bm S_2$ favors $+x$. When this anomalous contribution
exceeds the normal contribution, the preferred canting
and the sideband DM sign reverse.
Both panels retain CDW and SOC. The arrows illustrate
spin correlations schematically; the momentum-dependent
competition is calculated in
Fig.~\ref{fig:main_momentum_reversal}.}
\label{fig:main_dm_mechanism}
\end{figure}

Figure~\ref{fig:main_dm_mechanism} gives a physical picture
of the pairing-induced reversal of the sideband DM exchange.
With antiferromagnetic Kondo coupling, $\bm S_1$ polarizes
nearby electrons in the opposite direction. SOC rotates
the induced polarization, which favors a transverse
orientation of $\bm S_2$ [panel (a)].
Singlet pairing introduces an additional connection:
an electron polarized by $\bm S_1$ is correlated with
an opposite-spin partner, whose coupling to $\bm S_2$
can favor the opposite orientation [panel (b)].
This pairing contribution appears as the anomalous
$F\bar F$ bubble in Fig.~\ref{fig:main_sc_bubble}(d).
Within the CDW-coupled channel, the charge modulation links the $\bm q$ and $\bm q+\bm Q_c$ magnetic sectors and sets the momentum-dependent balance between the normal and anomalous amplitudes shown in Fig.~\ref{fig:main_momentum_reversal}(b), while the hole spin vertex $-\sigma_a^T$ in the anomalous $F\bar F$ loop provides the relative minus sign that opposes normal propagation.
When the anomalous contribution dominates, $\bm S_2$ favors the opposite canting
direction, corresponding to a reversal of the sideband
DM exchange.

\section{Discussion}
\label{sec:discussion}

Our results show that CDW order induces a sideband DM
exchange coupling magnetic modes separated by its
ordering wave vector.
This extends the CDW-induced coupling between magnetic
modes~\cite{Aoyama2025} to antisymmetric exchange
in a spin--orbit-coupled system.
SOC enables the DM exchange, while the CDW supplies
the momentum transfer required for the sideband channel.
Superconductivity modifies this CDW-induced sideband DM exchange: it changes normal propagation and adds an anomalous contribution associated with
pairing correlations (Fig.~\ref{fig:main_sc_bubble}).
For the parameters studied here, the anomalous
contribution opposes the normal one and can dominate,
reversing the DM sign.
This mechanism operates with a singlet pairing order
parameter, in contrast to DM-type exchange generated
by nonunitary triplet or mixed-parity
pairing~\cite{Ouassou2024,Ouassou2025}.
It also connects to studies of superconducting feedback
on chiral magnetic and pair-density-wave
textures~\cite{Silaev2021}.

The sideband DM exchange couples magnetic Fourier components
at $\bm q$ and $\bm q+\bm Q_c$.
In real space, for the period-two stripe $\bm Q_c=(\pi,0)$, this sideband channel corresponds to a spatially modulated DM contribution whose sign alternates as $(-1)^{i_x}$ across the CDW stripes. Within a fixed CDW domain, its sign reversal therefore flips the preferred sense of additional chiral canting on alternating sublattices, changing the relative rotation between the $\bm q$ and $\bm q+\bm Q_c$ magnetic components while the charge modulation persists.
The coupling of distinct magnetic components is relevant
to CDW magnets such as DyTe$_3$, where coupled commensurate
and incommensurate order has been described using
CDW-modulated local anisotropy~\cite{Akatsuka2024}.
Electric-field tuning of DM interactions likewise
demonstrates how changes in chiral exchange affect
spin chirality and dynamics~\cite{Dai2023}.
Here the superconductivity-induced reversal occurs
over a finite momentum interval, providing a
wavelength-dependent contribution to the competition
between magnetic configurations.

Magnetic adatoms and engineered spin chains on superconducting CDW substrates offer possible settings for testing this mechanism~\cite{Liebhaber2022,Rutten2025}. Tracking the charge modulation together with spin-sensitive exchange signatures across the superconducting onset could distinguish electronic-response reconstruction from CDW amplitude suppression. Magnetic adatom chains exhibit rich subgap spectra shaped
by orbital hybridization~\cite{Rutten2025Hybridization}.
Combining local spectroscopy with measurements of the
relative spin orientation would help connect superconducting
electronic states to changes in the preferred magnetic canting.
Extending the present calculation to CDW superconductors
such as $2H$-NbSe$_2$, incorporating their multiband
electronic structure, CDW periodicity, and
SOC~\cite{Valla2004,Arguello2015,Hanaguri2026,Zhu2026SC},
would enable material-specific predictions.

The present calculation isolates electron-mediated DM exchange
in a static SC--CDW background to $O(J_K^2)$ for a representative coexistence parameter set; quantitatively, the momentum and temperature window of sign reversal depends on the Fermi-surface geometry, SOC strength, and the ratio of superconducting to CDW gaps.
Extensions could incorporate exchange enhancement associated
with YSR bound states~\cite{Yao2014} and long-range interactions
mediated by superconducting phase
relaxation~\cite{Malshukov2018}.
A further direction concerns the spatial coherence of charge
order. Gaussian fluctuations can modify the density-wave
equation of state~\cite{Hoyer2018}, and thermal phasons can
couple CDW pinning to its amplitude~\cite{YangChen2026}.
Experiments also show that superconductivity can reinforce
CDW phase coherence even while suppressing its
amplitude~\cite{Lee2026Coherence}.
These observations motivate investigating how the spatial
coherence of charge order, in addition to its amplitude,
affects CDW-mediated DM exchange.

\begin{acknowledgments}
The author thanks Liu Yang, Yufei Zhu, Jiaxing Zhang, and Jiadu Lin for helpful discussions, and R. A. Serota and Navid Ebrahimi for discussions at an early stage of this work.
\end{acknowledgments}
\FloatBarrier
\clearpage
\onecolumngrid
\appendix

\section{Microscopic free-energy derivation of the CDW sideband DM interaction}
\label{app:dm_free_energy}

We derive the diagonal and sideband DM kernels. In the weak-CDW limit, we obtain the quadratic correction to the diagonal DM kernel and the linear onset of the sideband kernel.

\subsection{From the complete Hamiltonian to the folded DM free energy}

The starting Hamiltonian is
\begin{align}
H&=H_0+H_{\rm SC}^{\rm int}+H_{\rm CDW}^{\rm int}+H_K,\\
H_0&=\sum_{\bm k}c_{\bm k}^\dagger
\left[\xi_{\bm k}\sigma_0+\alpha(\sin k_y\sigma_x-\sin k_x\sigma_y)\right]c_{\bm k},
\quad\xi_{\bm k}=-2t(\cos k_x+\cos k_y)-\mu,\\
H_{\rm SC}^{\rm int}&=-\frac{U}{N}
\sum_{\bm k,\bm k'}c^\dagger_{\bm k\uparrow}c^\dagger_{-\bm k\downarrow}
c_{-\bm k'\downarrow}c_{\bm k'\uparrow},\\
H_{\rm CDW}^{\rm int}&=-\frac{g}{4N}
\Big[\sum_{\bm k,\sigma}
(c^\dagger_{\bm k+\bm Q_c,\sigma}c_{\bm k\sigma}+\mathrm{H.c.})\Big]^2,
\quad\bm Q_c=(\pi,0),\\
H_K&=J_K\sum_i\bm S_i\cdot\bm s_i,
\quad\bm s_i=\frac12c_i^\dagger\bm\sigma c_i.
\label{eq:appA_full_H}
\end{align}
The kinetic and pairing sums run over the original BZ, while the CDW bilinear is summed over the RBZ, counting each pair of folded sectors once.

For static localized spins, the electronic and Kondo Euclidean actions are
$S_{\rm el}=\int_0^\beta d\tau\,[\sum_i\bar c_i\partial_\tau c_i+H_0+H_{\rm SC}^{\rm int}+H_{\rm CDW}^{\rm int}]$
and $S_K=\int_0^\beta d\tau\,H_K$.
Writing $S_0=\int_0^\beta d\tau\sum_{\bm k}\bar c_{\bm k}[\partial_\tau+h_0(\bm k)]c_{\bm k}$,
we first decouple the electronic interactions exactly using a complex pairing HS field $\Delta(\tau)$ and a real density HS field $\rho(\tau)$:
\begingroup
\footnotesize
\begin{align}
\mathcal Z
&=\int\mathcal D[\bar c,c]\,
\exp\!\left\{
-S_0+\int_0^\beta d\tau\left[
\frac UN\sum_{\bm k,\bm k'}
\bar c_{\bm k\uparrow}\bar c_{-\bm k\downarrow}
c_{-\bm k'\downarrow}c_{\bm k'\uparrow}
+\frac g{4N}\left(
\sum_{\bm k,\sigma}
[\bar c_{\bm k+\bm Q_c,\sigma}c_{\bm k\sigma}
+\bar c_{\bm k\sigma}c_{\bm k+\bm Q_c,\sigma}]
\right)^2
\right]\right\}
\nonumber\\
&\propto
\int\mathcal D[\Delta^*,\Delta,\rho]\,
\mathcal D[\bar c,c]\,
\exp\!\left\{
-S_0-\int_0^\beta d\tau\left[
\frac{N|\Delta|^2}{U}
+\frac{N\rho^2}{g}
-\sum_{\bm k}
(\Delta^*c_{-\bm k\downarrow}c_{\bm k\uparrow}
+\Delta\bar c_{\bm k\uparrow}\bar c_{-\bm k\downarrow})
-\rho\sum_{\bm k,\sigma}
(\bar c_{\bm k+\bm Q_c,\sigma}c_{\bm k\sigma}
+\bar c_{\bm k\sigma}c_{\bm k+\bm Q_c,\sigma})
\right]\right\}.
\label{eq:appA_HS_transform}
\end{align}
\endgroup
All fields inside the time integral are evaluated at $\tau$.
The last line defines $\mathcal Z\propto\int\mathcal D[\Delta^*,\Delta,\rho,\bar c,c]e^{-S_{\rm HS}}$.
The spin-dependent partition function additionally contains $e^{-S_K}$.
At fixed HS fields, the electronic Hamiltonian is
\begin{align}
H_{{\rm el},{\rm HS}}
&=H_0+N\left(\frac{|\Delta|^2}{U}+\frac{\rho^2}{g}\right)
-\sum_{\bm k}(\Delta c^\dagger_{\bm k\uparrow}c^\dagger_{-\bm k\downarrow}+\mathrm{H.c.})
-\rho\sum_{\bm k,\sigma}
(c^\dagger_{\bm k+\bm Q_c,\sigma}c_{\bm k\sigma}+\mathrm{H.c.}).
\end{align}
We now restrict the HS fields to static values, determined by minimizing the grand potential in Appendix~\ref{app:microscopic_functional}.
For the matrix convention below, we reverse the signs of both HS fields and retain the notation $\Delta=\Delta_{\rm SC}$ and $\rho=\Delta_{\rm CDW}$.
These sign choices correspond to a global pairing phase shift and a one-site CDW translation.

In the folded sector--Nambu--spin basis, we use
\begin{equation}
\Phi_{\bm k}=
\left(c_{\bm k},c^\dagger_{-\bm k},
c_{\bm k+\bm Q_c},c^\dagger_{-\bm k-\bm Q_c}\right)^T,
\label{eq:appA_folded_spinor}
\end{equation}
where $c_{\bm k}=(c_{\bm k\uparrow},c_{\bm k\downarrow})^T$.
The Nambu spinors are eight-component columns formed by stacking the spin components of the listed blocks.
Transposes within individual blocks are suppressed in these definitions; Hermitian-conjugate and barred spinors are rows.
The electronic kernel is
\begin{align}
&h_F(\bm k;\rho)=
\begin{pmatrix}
h_0(\bm k)&\rho\sigma_0\\
\rho\sigma_0&h_0(\bm k+\bm Q_c)
\end{pmatrix},
\quad
\mathcal H_8(\bm k;\Delta,\rho)=
\begin{pmatrix}
H_0(\bm k;\Delta)&\rho\tau_z\otimes\sigma_0\\
\rho\tau_z\otimes\sigma_0&H_1(\bm k;\Delta)
\end{pmatrix}_{\lambda},\\
&\mathcal G^{-1}(\bm k,\ii\omega_n)
=\ii\omega_n-\mathcal H_8(\bm k;\Delta,\rho).
\label{eq:appA_background_kernel}
\end{align}
Here $H_a(\bm k;\Delta)$ is the sector block in Eq.~\eqref{eq:main_H8}.
Explicitly,
\begin{equation}
\mathcal H_8(\bm k;\Delta,\rho)=
\begin{pmatrix}
h_0(\bm k)&\ii\Delta\sigma_y&\rho\sigma_0&0\\
-\ii\Delta^*\sigma_y&-h_0^T(-\bm k)&0&-\rho\sigma_0\\
\rho\sigma_0&0&h_0(\bm k+\bm Q_c)&\ii\Delta\sigma_y\\
0&-\rho\sigma_0&-\ii\Delta^*\sigma_y&-h_0^T(-\bm k-\bm Q_c)
\end{pmatrix}.
\label{eq:appA_H8_explicit}
\end{equation}
Each entry is a $2\times2$ spin block.
Fermionic reordering gives the negative transposed hole blocks, while $(\ii\sigma_y)^\dagger=-\ii\sigma_y$ fixes the conjugate pairing blocks.

The static HS action in imaginary time is
\begin{equation}
S_{\rm HS}
=\beta N\left(\frac{|\Delta|^2}{U}+\frac{\rho^2}{g}\right)
+\frac12\int_0^\beta d\tau
\sum_{\bm k\in{\rm RBZ}}
\bar\Phi_{\bm k}(\tau)
\left[\partial_\tau+\mathcal H_8(\bm k;\Delta,\rho)\right]
\Phi_{\bm k}(\tau),
\end{equation}
where
$\Phi_{\bm k}(\tau)
=(c_{\bm k}(\tau),\bar c_{-\bm k}(\tau),
c_{\bm k+\bm Q_c}(\tau),\bar c_{-\bm k-\bm Q_c}(\tau))^T$
is the Grassmann counterpart of Eq.~\eqref{eq:appA_folded_spinor}, and
$\bar\Phi_{\bm k}(\tau)
=(\bar c_{\bm k}(\tau),c_{-\bm k}^{T}(\tau),
\bar c_{\bm k+\bm Q_c}(\tau),c_{-\bm k-\bm Q_c}^{T}(\tau))$.
The fields $c$ and $\bar c$ are independent Grassmann variables.
An additive term independent of the HS fields is omitted.

Using the temporal Fourier conventions
$c_{\bm k}(\tau)=\beta^{-1/2}\sum_n e^{-\ii\omega_n\tau}c_{\bm k n}$
and
$\bar c_{\bm k}(\tau)=\beta^{-1/2}\sum_n e^{\ii\omega_n\tau}\bar c_{\bm k n}$,
with $\omega_n=(2n+1)\pi T$, the identity $-\omega_n=\omega_{-n-1}$ gives
\begin{equation}
\Phi_{\bm k}(\tau)
=\frac1{\sqrt\beta}\sum_n e^{-\ii\omega_n\tau}\Phi_{\bm k n},
\qquad
\Phi_{\bm k n}=
\begin{pmatrix}
c_{\bm k n}\\
\bar c_{-\bm k,-n-1}\\
c_{\bm k+\bm Q_c,n}\\
\bar c_{-\bm k-\bm Q_c,-n-1}
\end{pmatrix}.
\end{equation}
The corresponding row satisfies
$\bar\Phi_{\bm k}(\tau)
=\beta^{-1/2}\sum_n e^{\ii\omega_n\tau}\bar\Phi_{\bm k n}$.
Using $\int_0^\beta d\tau\,e^{\ii(\omega_n-\omega_m)\tau}=\beta\delta_{nm}$, we obtain
\begin{equation}
S_{\rm HS}
=\beta N\left(\frac{|\Delta|^2}{U}+\frac{\rho^2}{g}\right)
-\frac12\sum_{\bm k\in{\rm RBZ},n}
\bar\Phi_{\bm k n}
\mathcal G^{-1}(\bm k,\ii\omega_n)\Phi_{\bm k n}.
\label{eq:appA_HS_action}
\end{equation}
Here $\mathcal G^{-1}=\ii\omega_n-\mathcal H_8$.
The RBZ counts the folded sectors once, and the factor $1/2$ removes Nambu duplication.
The HS field term $N(|\Delta|^2/U+\rho^2/g)$ is included in the spin-independent reference $F_0$.
We expand in $J_K$ to second order while retaining the full SC and CDW dependence of $\mathcal G$.

With $c_i=N^{-1/2}\sum_{\bm k}e^{\ii\bm k\cdot\bm R_i}c_{\bm k}$, we define
$S_{\bm q}^a=\sum_i e^{\ii\bm q\cdot\bm R_i}S_i^a$
and
$s_{\bm q}^a=\sum_i e^{\ii\bm q\cdot\bm R_i}s_i^a$.
Then $s_{\bm q}^a=\frac12\sum_{\bm k}c_{\bm k+\bm q}^\dagger\sigma_a c_{\bm k}$, and
\begin{align}
H_K
&=\frac{J_K}{N}\sum_{\bm q,a}S_{-\bm q}^{a}s_{\bm q}^{a}
=\frac{J_K}{2N}\sum_{\bm k,\bm q,a}
S_{-\bm q}^{a}c_{\bm k+\bm q}^\dagger\sigma_a c_{\bm k}.
\label{eq:appA_HK_fourier}
\end{align}

For the period-two problem, let $\bm q_\mu=\bm q+\mu\bm Q_c$, with $\mu=0,1$.
The spin vertex in a single Nambu--spin sector is
\begin{equation}
\Sigma_a=
\begin{pmatrix}
\sigma_a&0\\
0&-\sigma_a^T
\end{pmatrix}.
\end{equation}
The physical spin density becomes
\begin{align}
s_{q_\mu}^a
&=\frac12\sum_{\bm k\in{\rm BZ}}
c_{\bm k+\bm q+\mu\bm Q_c}^\dagger\sigma_a c_{\bm k}
=\frac12\sum_{\bm k\in{\rm RBZ}}
\Big[
c_{\bm k+\bm q+\mu\bm Q_c}^\dagger\sigma_a c_{\bm k}
+
c_{\bm k+\bm q+(1+\mu)\bm Q_c}^\dagger
\sigma_a c_{\bm k+\bm Q_c}
\Big]
\nonumber\\
&=\frac14\sum_{\bm k\in{\rm RBZ}}
\Big[
c_{\bm k+\bm q+\mu\bm Q_c}^\dagger\sigma_a c_{\bm k}
+
c_{\bm k+\bm q+(1+\mu)\bm Q_c}^\dagger
\sigma_a c_{\bm k+\bm Q_c}
+
c_{-\bm k+\bm q+\mu\bm Q_c}^\dagger\sigma_a c_{-\bm k}
+
c_{-\bm k+\bm q+(1+\mu)\bm Q_c}^\dagger
\sigma_a c_{-\bm k+\bm Q_c}
\Big]
\nonumber\\
&=\frac14\sum_{\bm k\in{\rm RBZ}}
\Big[
c_{\bm k+\bm q+\mu\bm Q_c}^\dagger\sigma_a c_{\bm k}
+
c_{\bm k+\bm q+(1+\mu)\bm Q_c}^\dagger
\sigma_a c_{\bm k+\bm Q_c}
+
c_{-\bm k}^\dagger\sigma_a c_{-\bm k-\bm q-\mu\bm Q_c}
+
c_{-\bm k+\bm Q_c}^\dagger
\sigma_a c_{-\bm k-\bm q-(1+\mu)\bm Q_c}
\Big]
\nonumber\\
&=\frac14\sum_{\bm k\in{\rm RBZ}}
\Big[
c_{\bm k+\bm q+\mu\bm Q_c}^\dagger\sigma_a c_{\bm k}
+
c_{\bm k+\bm q+(1+\mu)\bm Q_c}^\dagger
\sigma_a c_{\bm k+\bm Q_c}
-
c_{-\bm k-\bm q-\mu\bm Q_c}^{T}
\sigma_a^T(c_{-\bm k}^\dagger)^T
-
c_{-\bm k-\bm q-(1+\mu)\bm Q_c}^{T}
\sigma_a^T(c_{-\bm k-\bm Q_c}^\dagger)^T
\Big]
\nonumber\\
&=\frac14\sum_{\bm k\in{\rm RBZ}}
\Phi_{\bm k+\bm q}^\dagger\Gamma_a^{(\mu)}\Phi_{\bm k},
\label{eq:spin_vertex}
\end{align}
where 
\begin{equation}
\Gamma_a^{(0)}=\lambda_0\otimes\Sigma_a,
\qquad
\Gamma_a^{(1)}=\lambda_x\otimes\Sigma_a.
\end{equation}
The hole terms in the fourth line of Eq.~\eqref{eq:spin_vertex} are reordered using
\begin{equation}
-c_{\bm r}^{T}\sigma_a^T(c_{\bm p}^\dagger)^T
=c_{\bm p}^\dagger\sigma_a c_{\bm r}
-\delta_{\bm r,\bm p}\operatorname{tr}_{\sigma}\sigma_a
=c_{\bm p}^\dagger\sigma_a c_{\bm r}.
\end{equation}
The hole terms therefore reproduce the electron terms, changing the prefactor from $1/2$ to $1/4$.
Here $2\bm Q_c$ is a reciprocal-lattice vector.
In the Grassmann formulation,
\begin{equation}
s_{q_\mu}^a(\tau)
=\frac14\sum_{\bm k\in{\rm RBZ}}
\bar\Phi_{\bm k+\bm q}(\tau)
\Gamma_a^{(\mu)}\Phi_{\bm k}(\tau).
\end{equation}

The connected cumulant expansion gives
\begin{align}
F-F_0
&=-\frac1\beta\ln\left\langle e^{-S_K}\right\rangle_0
=\frac1\beta\langle S_K\rangle_0
-\frac1{2\beta}\langle S_K^2\rangle_{0,c}
+O(J_K^3).
\end{align}
The linear term vanishes because time-reversal symmetry gives $\langle s_{\bm q}^a\rangle_0=0$.
Substituting the Fourier Kondo coupling and using time-translation invariance gives
\begin{align}
F^{(2)}
&=-\frac{J_K^2}{2\beta N^2}\sum_{q_x,\mu,\nu,a,b}
S_{-q_\mu}^aS_{q_\nu}^b
\int_0^\beta d\tau\,d\tau'
\langle T_\tau s_{q_\mu}^a(\tau)s_{-q_\nu}^b(\tau')\rangle_c
\nonumber\\
&=-\frac{J_K^2}{2N^2}\sum_{q_x,\mu,\nu,a,b}
S_{-q_\mu}^aS_{q_\nu}^b
\int_0^\beta d\tau\,
\langle T_\tau s_{q_\mu}^a(\tau)s_{-q_\nu}^b(0)\rangle_c
\nonumber\\
&=-\frac{J_K^2}{2N}
\sum_{q_x\in\RBZ}\sum_{\mu,\nu=0,1}\sum_{a,b}
\Pi_{ab}^{\mu\nu}(q_x)S_{-q_\mu}^aS_{q_\nu}^b,
\label{eq:appA_F2}
\end{align}
where
$\Pi_{ab}^{\mu\nu}(q_x)
=N^{-1}\int_0^\beta d\tau\,
\langle T_\tau s_{q_\mu}^a(\tau)s_{-q_\nu}^b(0)\rangle_c$.
At the Gaussian electronic saddle, Wick contraction gives
\begin{align}
\Pi_{ab}^{\mu\nu}(q_x)
&=\frac1{16N}\int_0^\beta d\tau
\sum_{\bm k,\bm p}
(\Gamma_a^{(\mu)})_{\alpha\beta}
(\Gamma_b^{(\nu)})_{\delta\gamma}
\left\langle T_\tau
\bar\Phi_{\bm k+\bm q,\alpha}(\tau)
\Phi_{\bm k,\beta}(\tau)
\bar\Phi_{\bm p-\bm q,\delta}(0)
\Phi_{\bm p,\gamma}(0)
\right\rangle_c
\nonumber\\
&=\frac1{16N}\int_0^\beta d\tau
\sum_{\bm k,\bm p}
(\Gamma_a^{(\mu)})_{\alpha\beta}
(\Gamma_b^{(\nu)})_{\delta\gamma}
\Big[
\left\langle T_\tau
\bar\Phi_{\bm k+\bm q,\alpha}(\tau)
\Phi_{\bm p,\gamma}(0)
\right\rangle
\left\langle T_\tau
\Phi_{\bm k,\beta}(\tau)
\bar\Phi_{\bm p-\bm q,\delta}(0)
\right\rangle
\nonumber\\
&\hspace{15em}
-
\left\langle T_\tau
\bar\Phi_{\bm k+\bm q,\alpha}(\tau)
\bar\Phi_{\bm p-\bm q,\delta}(0)
\right\rangle
\left\langle T_\tau
\Phi_{\bm k,\beta}(\tau)
\Phi_{\bm p,\gamma}(0)
\right\rangle
\Big].
\label{eq:appA_wick_contractions}
\end{align}
Here $\bm q=q_x\hat{\bm x}$, and repeated internal indices
are summed. The Nambu fields obey
$\bar\Phi_{\bm k}(\tau)=\Phi_{-\bm k}^{T}(\tau)U_{\rm ph}$,
where $U_{\rm ph}=\lambda_0\otimes\tau_x\otimes\sigma_0$
and $U_{\rm ph}^{T}=U_{\rm ph}^{-1}=U_{\rm ph}$.
Equivalently,
$\Phi_{\bm k}(\tau)=U_{\rm ph}\bar\Phi_{-\bm k}^{T}(\tau)$.
In components, these relations read
$\bar\Phi_{\bm k,\alpha}(\tau)
=\sum_r(U_{\rm ph})_{\alpha r}\Phi_{-\bm k,r}(\tau)$
and
$\Phi_{\bm k,\alpha}(\tau)
=\sum_r(U_{\rm ph})_{\alpha r}\bar\Phi_{-\bm k,r}(\tau)$.
Using
$\mathcal G_{\bm k}(\tau)
=-\langle T_\tau\Phi_{\bm k}(\tau)\bar\Phi_{\bm k}(0)\rangle$,
the two same-field contractions become
\begin{align}
\left\langle T_\tau
\bar\Phi_{\bm k+\bm q,\alpha}(\tau)
\bar\Phi_{\bm p-\bm q,\delta}(0)
\right\rangle
&=
(U_{\rm ph})_{\alpha r}
\left\langle T_\tau
\Phi_{-\bm k-\bm q,r}(\tau)
\bar\Phi_{\bm p-\bm q,\delta}(0)
\right\rangle
\nonumber\\
&=
-\delta_{\bm p,-\bm k}
[U_{\rm ph}\mathcal G_{-\bm k-\bm q}(\tau)]_{\alpha\delta},
\nonumber\\
\left\langle T_\tau
\Phi_{\bm k,\beta}(\tau)\Phi_{\bm p,\gamma}(0)
\right\rangle
&=
\left\langle T_\tau
\Phi_{\bm k,\beta}(\tau)
\bar\Phi_{-\bm p,s}(0)
\right\rangle
(U_{\rm ph})_{s\gamma}
\nonumber\\
&=
-\delta_{\bm p,-\bm k}
[\mathcal G_{\bm k}(\tau)U_{\rm ph}]_{\beta\gamma}.
\end{align}
After the $\bm p$ sum, their contribution, including the
Wick minus sign, is
\begin{align}
&-\sum_{\alpha\beta\delta\gamma}
(\Gamma_a^{(\mu)})_{\alpha\beta}
(\Gamma_b^{(\nu)})_{\delta\gamma}
[U_{\rm ph}\mathcal G_{-\bm k-\bm q}(\tau)]_{\alpha\delta}
[\mathcal G_{\bm k}(\tau)U_{\rm ph}]_{\beta\gamma}
\nonumber\\
&=-\sum_{\alpha\beta\gamma\delta}
(\Gamma_a^{(\mu)})_{\alpha\beta}
[\mathcal G_{\bm k}(\tau)U_{\rm ph}]_{\beta\gamma}
[(\Gamma_b^{(\nu)})^T]_{\gamma\delta}
[\mathcal G_{-\bm k-\bm q}^{T}(\tau)U_{\rm ph}]_{\delta\alpha}
\nonumber\\
&=-\operatorname{Tr}\Big[
\Gamma_a^{(\mu)}\mathcal G_{\bm k}(\tau)U_{\rm ph}
(\Gamma_b^{(\nu)})^T
\mathcal G_{-\bm k-\bm q}^{T}(\tau)U_{\rm ph}
\Big].
\end{align}
The transposes in the second line follow from
$(\Gamma_b^{(\nu)})_{\delta\gamma}
=[(\Gamma_b^{(\nu)})^T]_{\gamma\delta}$
and
$[U_{\rm ph}\mathcal G]_{\alpha\delta}
=[\mathcal G^T U_{\rm ph}]_{\delta\alpha}$.

Fermionic time ordering and time-translation invariance give
\begin{align}
[\mathcal G_{-\bm k}^{T}(\tau)]_{\alpha\beta}
&=-\left\langle T_\tau
\Phi_{-\bm k,\beta}(\tau)\bar\Phi_{-\bm k,\alpha}(0)
\right\rangle
\nonumber\\
&=-(U_{\rm ph})_{\beta r}(U_{\rm ph})_{s\alpha}
\left\langle T_\tau
\bar\Phi_{\bm k,r}(\tau)\Phi_{\bm k,s}(0)
\right\rangle
\nonumber\\
&=(U_{\rm ph})_{\beta r}(U_{\rm ph})_{s\alpha}
\left\langle T_\tau
\Phi_{\bm k,s}(0)\bar\Phi_{\bm k,r}(\tau)
\right\rangle
\nonumber\\
&=-[U_{\rm ph}\mathcal G_{\bm k}(-\tau)
U_{\rm ph}]_{\alpha\beta}.
\end{align}
Thus
$\mathcal G_{-\bm k-\bm q}^{T}(\tau)
=-U_{\rm ph}\mathcal G_{\bm k+\bm q}(-\tau)U_{\rm ph}$.
Substituting this relation into the second contraction and
cyclically permuting the trace gives
\begin{align}
&-\operatorname{Tr}\Big[
\Gamma_a^{(\mu)}\mathcal G_{\bm k}(\tau)U_{\rm ph}
(\Gamma_b^{(\nu)})^T
\mathcal G_{-\bm k-\bm q}^{T}(\tau)U_{\rm ph}
\Big]
\nonumber\\
&=\operatorname{Tr}\Big[
U_{\rm ph}(\Gamma_b^{(\nu)})^T U_{\rm ph}
\mathcal G_{\bm k+\bm q}(-\tau)
\Gamma_a^{(\mu)}\mathcal G_{\bm k}(\tau)
\Big]
\nonumber\\
&=-\operatorname{Tr}\Big[
\Gamma_b^{(\nu)}\mathcal G_{\bm k+\bm q}(-\tau)
\Gamma_a^{(\mu)}\mathcal G_{\bm k}(\tau)
\Big],
\end{align}
where
$U_{\rm ph}(\Gamma_b^{(\nu)})^T U_{\rm ph}
=-\Gamma_b^{(\nu)}$ is used. The two contractions reduce to
\begin{align}
\Pi_{ab}^{\mu\nu}(q_x)
&=-\frac1{16N}\int_0^\beta d\tau
\sum_{\bm k}
\Big\{
\operatorname{Tr}\left[
\Gamma_b^{(\nu)}
\mathcal G_{\bm k+\bm q}(-\tau)
\Gamma_a^{(\mu)}
\mathcal G_{\bm k}(\tau)
\right]
+
\operatorname{Tr}\left[
\Gamma_a^{(\mu)}
\mathcal G_{\bm k}(\tau)
U_{\mathrm{ph}}(\Gamma_b^{(\nu)})^T
\mathcal G_{-\bm k-\bm q}^{T}(\tau)U_{\mathrm{ph}}
\right]
\Big\}
\nonumber\\
&=-\frac1{16N}\int_0^\beta d\tau
\sum_{\bm k}
\operatorname{Tr}\left[
\left(\Gamma_b^{(\nu)}
-U_{\mathrm{ph}}(\Gamma_b^{(\nu)})^T U_{\mathrm{ph}}\right)
\mathcal G_{\bm k+\bm q}(-\tau)
\Gamma_a^{(\mu)}
\mathcal G_{\bm k}(\tau)
\right]
\nonumber\\
&=-\frac1{8N}\int_0^\beta d\tau
\sum_{\bm k}
\operatorname{Tr}\left[
\Gamma_b^{(\nu)}
\mathcal G_{\bm k+\bm q}(-\tau)
\Gamma_a^{(\mu)}
\mathcal G_{\bm k}(\tau)
\right]
\nonumber\\
&=-\frac{T^2}{8N}
\sum_{\bm k,n,m}
\int_0^\beta d\tau\,
e^{\ii(\omega_m-\omega_n)\tau}
\operatorname{Tr}\left[
\Gamma_b^{(\nu)}
\mathcal G(\bm k+\bm q,\ii\omega_m)
\Gamma_a^{(\mu)}
\mathcal G(\bm k,\ii\omega_n)
\right]
\nonumber\\
&=-\frac{T}{8N}\sum_{\bm k,n}
\operatorname{Tr}\left[
\Gamma_b^{(\nu)}
\mathcal G(\bm k+q_x\hat{\bm x},\ii\omega_n)
\Gamma_a^{(\mu)}
\mathcal G(\bm k,\ii\omega_n)
\right].
\label{eq:appA_bubble}
\end{align}

The DM term is already contained in Eq.~\eqref{eq:appA_F2}.  Keeping only the \(xz\) and \(zx\) pieces and separating them into symmetric and antisymmetric combinations gives, without introducing an intermediate exchange tensor,
\begin{align}
F_{xz,zx}^{(2)}
&=-\frac{J_K^2}{2N}\sum_{q_x,\mu,\nu}
\Big[\Pi_{xz}^{\mu\nu}(q_x)S_{-q_\mu}^x S_{q_\nu}^z
+\Pi_{zx}^{\mu\nu}(q_x)S_{-q_\mu}^z S_{q_\nu}^x\Big] \nonumber \\
&=-\frac{J_K^2}{4N}\sum_{q_x,\mu,\nu}
\Big\{\big[\Pi_{xz}^{\mu\nu}(q_x)+\Pi_{zx}^{\mu\nu}(q_x)\big]
\bigl(S_{-q_\mu}^x S_{q_\nu}^z+S_{-q_\mu}^z S_{q_\nu}^x\bigr) \nonumber \\
&\qquad\qquad\quad
+\big[\Pi_{xz}^{\mu\nu}(q_x)-\Pi_{zx}^{\mu\nu}(q_x)\big]
\bigl(S_{-q_\mu}^x S_{q_\nu}^z-S_{-q_\mu}^z S_{q_\nu}^x\bigr)\Big\}\nonumber \\
&=-\frac{J_K^2}{4N}\sum_{q_x,\mu,\nu}
\bigl(\Pi_{xz}^{\mu\nu}+\Pi_{zx}^{\mu\nu}\bigr)
\bigl(S_{-q_\mu}^xS_{q_\nu}^z+S_{-q_\mu}^zS_{q_\nu}^x\bigr)
+\frac{J_K^2}{4N}\sum_{q_x,\mu,\nu}
\bigl(\Pi_{xz}^{\mu\nu}-\Pi_{zx}^{\mu\nu}\bigr)
\left[\bm S_{-q_\mu}\times\bm S_{q_\nu}\right]_y
\nonumber\\
&=-\frac{J_K^2}{4N}\sum_{q_x,\mu,\nu}
\bigl(\Pi_{xz}^{\mu\nu}+\Pi_{zx}^{\mu\nu}\bigr)
\bigl(S_{-q_\mu}^xS_{q_\nu}^z+S_{-q_\mu}^zS_{q_\nu}^x\bigr)
+\frac{\ii}{N}\sum_{q_x,\mu,\nu}
D_y^{\mu\nu}(q_x)
\left[\bm S_{-q_\mu}\times\bm S_{q_\nu}\right]_y,
\label{eq:Ftwo}
\end{align}
which fixes the DM amplitude as
\begin{equation}
{
D_y^{\mu\nu}(q_x)
=-\frac{\ii J_K^2}{4}
\left[\Pi_{xz}^{\mu\nu}(q_x)-\Pi_{zx}^{\mu\nu}(q_x)\right].
}
\label{eq:appA_D_from_F2}
\end{equation}
Inserting Eq.~\eqref{eq:appA_bubble} into Eq.~\eqref{eq:appA_D_from_F2} gives the direct response:
\begin{equation}
D_y^{\mu\nu}(q_x)
=\frac{\ii J_K^2T}{32N}\sum_{\bm k,\omega_n}
\Big\{\operatorname{Tr}\big[
\Gamma_z^{(\nu)}\mathcal G_{\bm k+q_x}
\Gamma_x^{(\mu)}\mathcal G_{\bm k}\big]-(x\leftrightarrow z)\Big\}.
\label{eq:appA_D_trace}
\end{equation}
For arbitrary static SC and CDW fields, resolve the full propagator into all eight eigenstates, $
\mathcal H_8(\bm k)|u_{n\bm k}\rangle = E_{n\bm k}|u_{n\bm k}\rangle,
\mathcal G_{\bm k}(\ii\omega_n) = \sum_{m=1}^{8}|u_{m\bm k}\rangle\langle u_{m\bm k}|/
(\ii\omega_n-E_{m\bm k})$. Substitution therefore yields
\begin{equation}
D_y^{\mu\nu}(q_x) = \frac{\ii J_K^2}{32N}\sum_{\bm k}\sum_{m,n}
\frac{f(E_{m,\bm k+q_x})-f(E_{n\bm k})}
{E_{m,\bm k+q_x}-E_{n\bm k}}\Big[
\langle u_{n\bm k}|\Gamma_z^{(\nu)}|u_{m,\bm k+q_x}\rangle
\langle u_{m,\bm k+q_x}|\Gamma_x^{(\mu)}|u_{n\bm k}\rangle-(x\leftrightarrow z)\Big].
\label{eq:appA_D_band}
\end{equation}
Here $\bm k+q_x$ denotes $\bm k+q_x\hat{\bm x}$ and $f(E)=(e^{\beta E}+1)^{-1}$. The band indices include positive and negative BdG energies; the Nambu de-duplication factor is already included in the prefactor. 

For real $\Delta$ and $\rho$, the coefficient $D_y^{\mu\nu}(q_x)$ is real for external momentum along $x$.
To see this, define
$U_{\rm r}=\lambda_0\otimes\tau_z\otimes\sigma_z$.
The Hamiltonian obeys
$U_{\rm r}\mathcal H_8(k_x,k_y)^*U_{\rm r}^\dagger
=\mathcal H_8(k_x,-k_y)$, so its propagator satisfies
$U_{\rm r}\mathcal G(k_x,k_y,\ii\omega_n)^*
U_{\rm r}^\dagger
=\mathcal G(k_x,-k_y,-\ii\omega_n)$.
The spin vertices transform as
$U_{\rm r}(\Gamma_x^{(\mu)})^*U_{\rm r}^\dagger
=-\Gamma_x^{(\mu)}$ and
$U_{\rm r}(\Gamma_z^{(\mu)})^*U_{\rm r}^\dagger
=\Gamma_z^{(\mu)}$.
Taking the complex conjugate of the bubble and relabeling
$k_y\to-k_y$ and $\omega_n\to-\omega_n$ therefore gives
$[\Pi_{xz}^{\mu\nu}(q_x)]^*=-\Pi_{xz}^{\mu\nu}(q_x)$
and
$[\Pi_{zx}^{\mu\nu}(q_x)]^*=-\Pi_{zx}^{\mu\nu}(q_x)$.
Equation~\eqref{eq:appA_D_from_F2} then yields
\begin{equation}
[D_y^{\mu\nu}(q_x)]^*=D_y^{\mu\nu}(q_x).
\label{eq:appA_DM_reality}
\end{equation}

Thus the DM part of the free energy in Eq.~\eqref{eq:Ftwo} is
\begin{align}
F_{\rm DM}^{(2)}=\frac1N\sum_{q_x\in\RBZ}\Big\{
&\ii D_y^{00}[\bm S_{-q_x}\times\bm S_{q_x}]_y
+\ii D_y^{11}[\bm S_{-(q_x+Q_c)}\times\bm S_{q_x+Q_c}]_y
\nonumber\\
+&\ii D_y^{01}[\bm S_{-q_x}\times\bm S_{q_x+Q_c}]_y
+\ii D_y^{10}[\bm S_{-(q_x+Q_c)}\times\bm S_{q_x}]_y
\Big\}.
\label{eq:appA_four_channels}
\end{align}
Hermiticity and Eq.~\eqref{eq:appA_DM_reality} give
$D_y^{10}(q_x)=[D_y^{01}(q_x)]^*=D_y^{01}(q_x)$.
The $11$ channel is the diagonal exchange at momentum
$q_x+Q_c$, so $D_y^{11}(q_x)=D_y^{00}(q_x+Q_c)$.

\subsection{Weak-CDW block expansion and the origin of the two scaling laws}
\label{app:weak_CDW_blocks}

We consider the weak-CDW expansion in a superconducting
background. The CDW vertex is
\begin{equation}
\Lambda_{\rm CDW}=\lambda_x\otimes\tau_z\otimes\sigma_0.
\end{equation}
At $\Delta_{\rm CDW}=0$, the Green function defined by
Eq.~\eqref{eq:appA_background_kernel} is diagonal
in folded-sector space:
\begin{equation}
\bar G(\bm k,\ii\omega_n)
\equiv\mathcal G(\bm k,\ii\omega_n;\Delta_{\rm CDW}=0)
=\begin{pmatrix}
g_0(\bm k,\ii\omega_n)&0\\
0&g_1(\bm k,\ii\omega_n)
\end{pmatrix}_{\lambda}.
\end{equation}
The sector propagators are
\begin{equation}
g_a(\bm k,\ii\omega_n)
=\left[
\ii\omega_n\mathbf 1_4-
\begin{pmatrix}
h_0(\bm k+a\bm Q_c)
&\ii\Delta_{\rm SC}\sigma_y\\
-\ii\Delta_{\rm SC}^{*}\sigma_y
&-h_0^{T}(-\bm k-a\bm Q_c)
\end{pmatrix}
\right]^{-1},
\qquad a=0,1.
\end{equation}
Here $g_0$ and $g_1$ are $4\times4$ Nambu--spin propagators in the $\bm k$ and $\bm k+\bm Q_c$ folded sectors, respectively; $\tau_z$ in the following block expressions abbreviates $\tau_z\otimes\sigma_0$.  The CDW perturbation is $\Delta_{\rm CDW}\Lambda_{\rm CDW}$.  The Dyson series in this representation is
\begin{align}
\mathcal G
&=\bar G
+\Delta_{\rm CDW}\,\bar G\Lambda_{\rm CDW}\bar G
+\Delta_{\rm CDW}^2\bar G\Lambda_{\rm CDW}\bar G\Lambda_{\rm CDW}\bar G+\cdots
\nonumber\\
&=\begin{pmatrix}
g_0&0\\
0&g_1
\end{pmatrix}
+\Delta_{\rm CDW}\begin{pmatrix}
0&g_0\tau_zg_1\\
g_1\tau_zg_0&0
\end{pmatrix}
+\Delta_{\rm CDW}^2\begin{pmatrix}
g_0\tau_zg_1\tau_zg_0&0\\
0&g_1\tau_zg_0\tau_zg_1
\end{pmatrix}+\cdots,
\end{align}
so the individual folded blocks are
\begin{align}
G_{00}&=g_0+\Delta_{\rm CDW}^2g_0\tau_zg_1\tau_zg_0+O(\Delta_{\rm CDW}^4),
&
G_{01}&=\Delta_{\rm CDW}\,g_0\tau_zg_1+O(\Delta_{\rm CDW}^3),
\nonumber\\
G_{11}&=g_1+\Delta_{\rm CDW}^2g_1\tau_zg_0\tau_zg_1+O(\Delta_{\rm CDW}^4),
&
G_{10}&=\Delta_{\rm CDW}\,g_1\tau_zg_0+O(\Delta_{\rm CDW}^3).
\label{eq:appA_block_expansion}
\end{align}
Equation~\eqref{eq:appA_block_expansion} already contains the selection rule: sector-diagonal propagators are even in \(\Delta_{\rm CDW}\), whereas sector-off-diagonal propagators are odd.

\begin{figure}[t]
\centering
\includegraphics[width=0.98\textwidth]{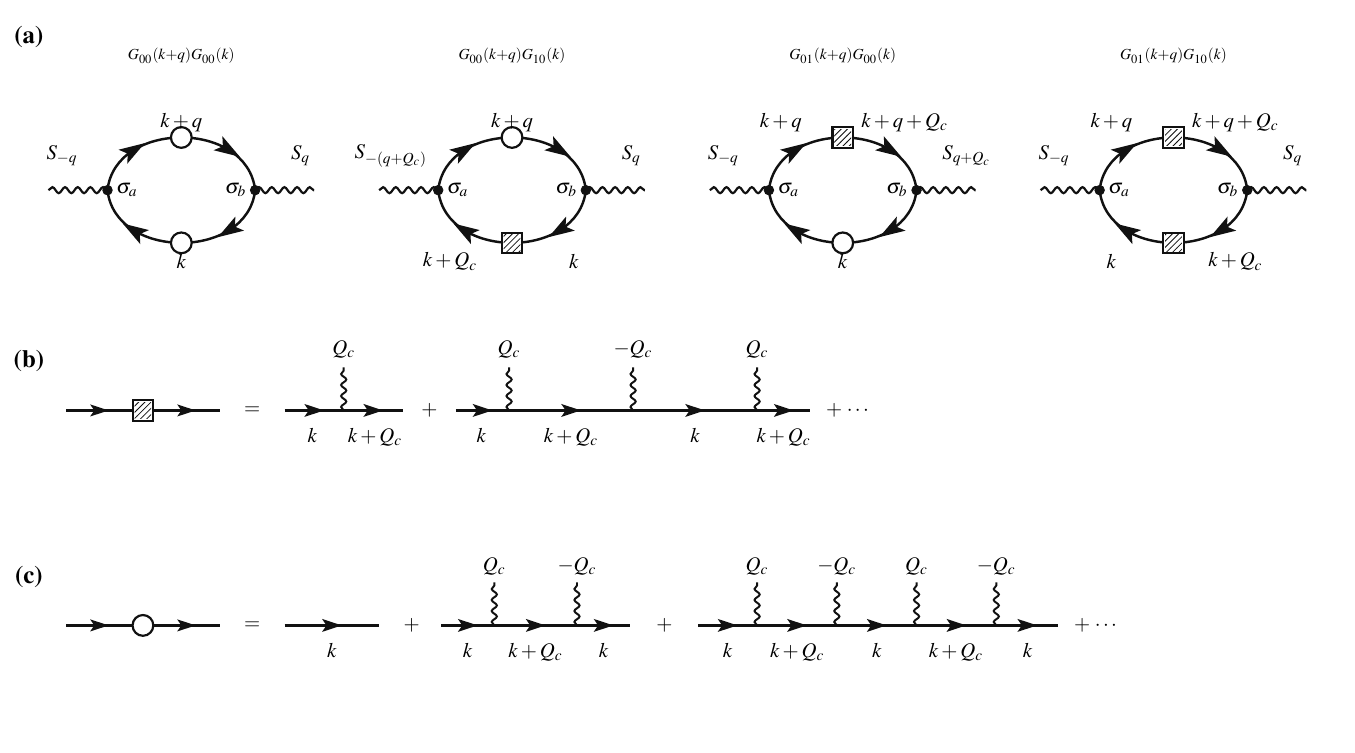}
\caption{Diagrammatic folded-sector bookkeeping for the weak-CDW expansion.  (a) Four elementary propagator-block pairings entering the diagonal and first-sideband bubbles.  Circles denote sector-diagonal dressed Green-function blocks and squares sector-off-diagonal blocks; the $0\leftrightarrow1$ partners have the same topology and are not repeated.  (b) A sector-off-diagonal block contains an odd number of static CDW insertions.  (c) A sector-diagonal block contains an even number.  The figure is the diagrammatic representation of Eq.~\eqref{eq:appA_block_expansion}.}
\label{fig:app_cdw_insertions}
\end{figure}

Figure~\ref{fig:app_cdw_insertions}(a) is the diagrammatic form of precisely this matrix expansion.  Its four elementary pairings are the ones that enter the two bubble traces below; panels (b,c) show why an off-diagonal propagator contains an odd number of CDW scatterings and a diagonal propagator an even number.

For the diagonal \(00\) term, performing the folded-sector trace in Eq.~\eqref{eq:appA_bubble} with $\bm q=q_x\hat{\bm x}$ gives
\begingroup
\small
\begin{align}
\Pi_{ab}^{00}(q_x)
&=-\frac{T}{8N}\sum_{\bm k,\omega_n}\operatorname{tr}\Big[
\Sigma_aG_{00}(\bm k)\Sigma_bG_{00}(\bm k+\bm q)
+\Sigma_aG_{01}(\bm k)\Sigma_bG_{10}(\bm k+\bm q)+\Sigma_aG_{10}(\bm k)\Sigma_bG_{01}(\bm k+\bm q)+\Sigma_aG_{11}(\bm k)\Sigma_bG_{11}(\bm k+\bm q)
\Big]
\nonumber\\
&=-\frac{T}{8N}\sum_{\bm k,\omega_n}\operatorname{tr}\Big[
\Sigma_a\bigl(g_0+O(\Delta_{\rm CDW}^2)\bigr)_{\bm k}
\Sigma_b\bigl(g_0+O(\Delta_{\rm CDW}^2)\bigr)_{\bm k+\bm q}
+\Sigma_aO(\Delta_{\rm CDW})_{\bm k}\Sigma_bO(\Delta_{\rm CDW})_{\bm k+\bm q}\nonumber\\
&\hspace{2cm}+\Sigma_aO(\Delta_{\rm CDW})_{\bm k}\Sigma_bO(\Delta_{\rm CDW})_{\bm k+\bm q}+\Sigma_a\bigl(g_1+O(\Delta_{\rm CDW}^2)\bigr)_{\bm k}
\Sigma_b\bigl(g_1+O(\Delta_{\rm CDW}^2)\bigr)_{\bm k+\bm q}\Big]
\nonumber\\
&=\Pi_{ab}^{00}(q_x)\big|_{\Delta_{\rm CDW}=0}+O(\Delta_{\rm CDW}^2).
\label{eq:appA_Pi00_scaling}
\end{align}
\endgroup
The antisymmetric projection in Eq.~\eqref{eq:appA_D_from_F2} therefore yields
\begin{equation}
{
D_y^{(0)}(q_x;\Delta_{\rm CDW})=D_y^{(0)}(q_x;0)+O(\Delta_{\rm CDW}^2),
\qquad
\delta D_y^{(0)}\propto\Delta_{\rm CDW}^2.
}
\label{eq:appA_D0_scaling}
\end{equation}

For the mixed \(01\) term the same block multiplication instead gives
\begingroup
\small
\begin{align}
\Pi_{ab}^{01}(q_x)
&=-\frac{T}{8N}\sum_{\bm k,\omega_n}\operatorname{tr}\Big[
\Sigma_aG_{00}(\bm k)\Sigma_bG_{10}(\bm k+\bm q)
+\Sigma_aG_{01}(\bm k)\Sigma_bG_{00}(\bm k+\bm q)+\Sigma_aG_{10}(\bm k)\Sigma_bG_{11}(\bm k+\bm q)
+\Sigma_aG_{11}(\bm k)\Sigma_bG_{01}(\bm k+\bm q)
\Big]
\nonumber\\
&=-\frac{T}{8N}\sum_{\bm k,\omega_n}\operatorname{tr}\Big[
\Sigma_a\bigl(g_0+O(\Delta_{\rm CDW}^2)\bigr)_{\bm k}\Sigma_bO(\Delta_{\rm CDW})_{\bm k+\bm q}
+\Sigma_aO(\Delta_{\rm CDW})_{\bm k}\Sigma_b\bigl(g_0+O(\Delta_{\rm CDW}^2)\bigr)_{\bm k+\bm q}
\nonumber\\
&\hspace{2cm}+\Sigma_aO(\Delta_{\rm CDW})_{\bm k}\Sigma_b\bigl(g_1+O(\Delta_{\rm CDW}^2)\bigr)_{\bm k+\bm q}
+\Sigma_a\bigl(g_1+O(\Delta_{\rm CDW}^2)\bigr)_{\bm k}\Sigma_bO(\Delta_{\rm CDW})_{\bm k+\bm q}
\Big]
\nonumber\\
&=O(\Delta_{\rm CDW})+O(\Delta_{\rm CDW}^3).
\label{eq:appA_Pi01_scaling}
\end{align}
\endgroup
Thus the first sideband is absent in the translation-invariant state and is induced by CDW order. Its leading contribution requires one CDW scattering,
\begin{equation}
{
D_y^{(1)}(q_x;\Delta_{\rm CDW})
=\Delta_{\rm CDW}\,c_1(q_x;\Delta_{\rm SC})+O(\Delta_{\rm CDW}^3),
\qquad
D_y^{(1)}\propto\Delta_{\rm CDW}.
}
\label{eq:appA_D1_scaling}
\end{equation}
Equations~\eqref{eq:appA_D0_scaling} and \eqref{eq:appA_D1_scaling} hold for an arbitrary superconducting background; their normal-state limit, $\Delta_{\rm SC}=0$, is verified numerically in Fig.~\ref{fig:main_channels}(c,d). The coefficient $c_1(q_x;\Delta_{\rm SC})$ is the derivative of the same magnetic bubble and is evaluated as a three-point vertex in Appendix~\ref{app:c1_triangle_derivation}.

\section{Field-theory triangle for the CDW-to-DM conversion coefficient}
\label{app:c1_triangle_derivation}

Appendix~\ref{app:dm_free_energy} established that the independent
period-two sideband obeys
$D_y^{(1)}=\Delta_{\rm CDW}c_1+O(\Delta_{\rm CDW}^3)$.
We now evaluate this coefficient by differentiating the
$O(J_K^2S^2)$ magnetic bubble with respect to the CDW field
and carrying the resulting three-point function to the spectral
formula used for the linear-CDW comparison in Fig.~\ref{fig:main_momentum_reversal} and the propagation-path decomposition in Fig.~\ref{fig:app_c1_paths}.

\subsection{Differentiating the mixed magnetic bubble}

Starting from Eq.~\eqref{eq:appA_D_from_F2}, the conversion
coefficient is
\begin{align}
c_1(q_x;\Delta_{\rm SC})
&=\left.
\frac{\partial D_y^{01}(q_x;\Delta_{\rm CDW})}
{\partial\Delta_{\rm CDW}}
\right|_{\Delta_{\rm CDW}=0}
\nonumber\\
&=-\frac{\ii J_K^2}{4}
\left.
\frac{\partial}{\partial\Delta_{\rm CDW}}
\left[
\Pi_{xz}^{01}(q_x;\Delta_{\rm CDW})
-\Pi_{zx}^{01}(q_x;\Delta_{\rm CDW})
\right]
\right|_{\Delta_{\rm CDW}=0}.
\label{eq:appC_c1_start}
\end{align}
The derivative of the mixed susceptibility follows
directly from the bubble:
\begin{align}
\left.
\frac{\partial\Pi_{ab}^{01}(q_x)}
{\partial\Delta_{\rm CDW}}
\right|_0
&=-\frac{T}{8N}\sum_{\bm k,\omega_n}
\left.
\frac{\partial}{\partial\Delta_{\rm CDW}}
\operatorname{Tr}\left[
\Gamma_b^{(1)}\mathcal G_{\bm k+q_x}
\Gamma_a^{(0)}\mathcal G_{\bm k}
\right]
\right|_0
\nonumber\\
&=-\frac{T}{8N}\sum_{\bm k,\omega_n}
\operatorname{Tr}\Bigg[
\Gamma_b^{(1)}
\left.\frac{\partial\mathcal G_{\bm k+q_x}}
{\partial\Delta_{\rm CDW}}\right|_0
\Gamma_a^{(0)}\bar G_{\bm k}
+
\Gamma_b^{(1)}\bar G_{\bm k+q_x}
\Gamma_a^{(0)}
\left.\frac{\partial\mathcal G_{\bm k}}
{\partial\Delta_{\rm CDW}}\right|_0
\Bigg].
\end{align}
Here $|_0$ denotes evaluation at $\Delta_{\rm CDW}=0$
with $\Delta_{\rm SC}$ held fixed, and
$\bar G_{\bm k}
=[\ii\omega_n-\mathcal H_8(\bm k;\Delta_{\rm SC},0)]^{-1}$.
The bar denotes evaluation at zero CDW amplitude;
$\bar G$ remains the full superconducting Nambu propagator.

\begin{figure}[t]
\centering
\includegraphics[width=0.6\columnwidth]
{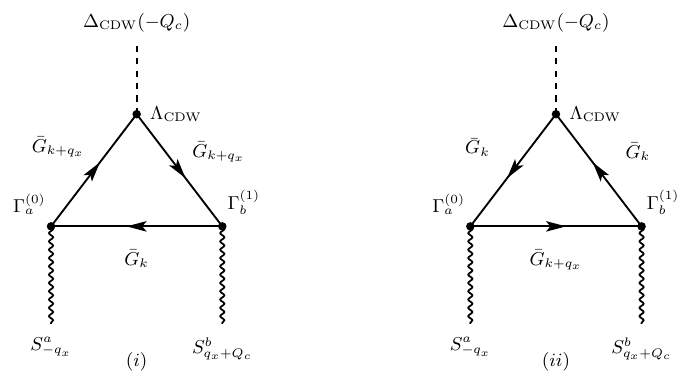}
\caption{
Triangle representation obtained by differentiating the
independent mixed bubble $\Pi_{ab}^{01}(q_x)$ with respect
to the CDW amplitude at $\Delta_{\rm CDW}=0$.
The two diagrams represent the insertions on the $k+q_x$ and
$k$ propagators in Eq.~\eqref{eq:appC_two_placements}.
The spin vertices are $\Gamma_a^{(0)}$ and $\Gamma_b^{(1)}$,
and the CDW vertex is $\Lambda_{\rm CDW}$.
The associated $10$ DM amplitude equals the $01$ amplitude
for the real saddle.
}
\label{fig:app_c1_triangle}
\end{figure}

We now apply the matrix identity
$\partial_{\Delta_{\rm CDW}}\mathcal G
=-\mathcal G(\partial_{\Delta_{\rm CDW}}\mathcal G^{-1})
\mathcal G
=\mathcal G(\partial_{\Delta_{\rm CDW}}\mathcal H_8)
\mathcal G$.
Since
$\partial_{\Delta_{\rm CDW}}\mathcal H_8
=\lambda_x\otimes\tau_z\otimes\sigma_0
\equiv\Lambda_{\rm CDW}$,
we have
$\left.\partial_{\Delta_{\rm CDW}}\mathcal G\right|_0
=\bar G\Lambda_{\rm CDW}\bar G$.
Substitution gives
\begin{equation}
\left.
\frac{\partial\Pi_{ab}^{01}(q_x)}
{\partial\Delta_{\rm CDW}}
\right|_0
=-\frac{T}{8N}\sum_{\bm k,\omega_n}
\operatorname{Tr}\Big[
\Gamma_b^{(1)}
\bar G_{\bm k+q_x}\Lambda_{\rm CDW}\bar G_{\bm k+q_x}
\Gamma_a^{(0)}\bar G_{\bm k}
+
\Gamma_b^{(1)}\bar G_{\bm k+q_x}
\Gamma_a^{(0)}
\bar G_{\bm k}\Lambda_{\rm CDW}\bar G_{\bm k}
\Big].
\label{eq:appC_two_placements}
\end{equation}
The two terms correspond to the two diagrams in
Fig.~\ref{fig:app_c1_triangle}: the CDW vertex is inserted
once on the shifted propagator and once on the unshifted
propagator.

\FloatBarrier

Substituting Eq.~\eqref{eq:appC_two_placements} into
Eq.~\eqref{eq:appC_c1_start} yields the explicit triangle
coefficient,
\begin{align}
c_1(q_x;\Delta_{\rm SC})
=\frac{\ii J_K^2T}{32N}\sum_{\bm k,\omega_n}
\operatorname{Tr}\Big\{&\Gamma_z^{(1)}
\bar G_{\bm k+q_x}\Lambda_{\rm CDW}\bar G_{\bm k+q_x}
\Gamma_x^{(0)}\bar G_{\bm k}
-\Gamma_x^{(1)}
\bar G_{\bm k+q_x}\Lambda_{\rm CDW}\bar G_{\bm k+q_x}
\Gamma_z^{(0)}\bar G_{\bm k}\nonumber \\
+&\Gamma_z^{(1)}\bar G_{\bm k+q_x}
\Gamma_x^{(0)}
\bar G_{\bm k}\Lambda_{\rm CDW}\bar G_{\bm k}
-\Gamma_x^{(1)}\bar G_{\bm k+q_x}
\Gamma_z^{(0)}
\bar G_{\bm k}\Lambda_{\rm CDW}\bar G_{\bm k}
\Big\}.
\label{eq:appC_c1_explicit}
\end{align}

To separate normal and anomalous propagation, we temporarily
group the electron components of $\Phi$ together and
the hole components together. The Green function
$\mathcal G=-\langle T_\tau\Phi\bar\Phi\rangle$
then takes the form
\begin{equation}
\mathcal G=
\begin{pmatrix}
G&F\\
\bar F&G_h
\end{pmatrix},
\qquad
\bar G=\left.\mathcal G\right|_{\Delta_{\rm CDW}=0}.
\label{eq:appB_eh_blocks}
\end{equation}
Here $G$ and $G_h$ are the electron--electron and
hole--hole propagators, while $F$ and $\bar F$ are
the electron--hole and hole--electron propagators.
Each $4\times4$ block acts in folded-sector and spin space.
The normal part retains the two diagonal blocks,
and the anomalous part retains the two off-diagonal blocks.
In the original $\lambda\otimes\tau\otimes\sigma$ basis,
these parts are selected by
\begin{align}
\bar G_{{\rm N},\bm k}
&=\frac12\Big[\bar G_{\bm k}
+(\lambda_0\otimes\tau_z\otimes\sigma_0)\bar G_{\bm k}
 (\lambda_0\otimes\tau_z\otimes\sigma_0)\Big],\nonumber\\
\bar G_{{\rm A},\bm k}
&=\frac12\Big[\bar G_{\bm k}
-(\lambda_0\otimes\tau_z\otimes\sigma_0)\bar G_{\bm k}
 (\lambda_0\otimes\tau_z\otimes\sigma_0)\Big],
\label{eq:appB_Nambu_split}
\end{align}
with $\bar G_{\bm k}=\bar G_{{\rm N},\bm k}+\bar G_{{\rm A},\bm k}$. The spin vertices and $\Lambda_{\rm CDW}$ are Nambu diagonal. A trace with an odd number of Nambu-off-diagonal factors therefore vanishes. Substituting Eq.~\eqref{eq:appB_Nambu_split} into both insertion terms of Eq.~\eqref{eq:appC_c1_explicit}, the terms with three normal propagators give directly
\begin{align}
c_1^{\rm N}(q_x;\Delta_{\rm SC},T)
=\frac{\ii J_K^2T}{32N}\sum_{\bm k,\omega_n}
\operatorname{Tr}\Big\{\Gamma_z^{(1)}\Big[
&\bar G_{{\rm N},\bm k+q_x}\Lambda_{\rm CDW}\bar G_{{\rm N},\bm k+q_x}
 \Gamma_x^{(0)}\bar G_{{\rm N},\bm k}
\nonumber\\
+&\bar G_{{\rm N},\bm k+q_x}\Gamma_x^{(0)}\bar G_{{\rm N},\bm k}
 \Lambda_{\rm CDW}\bar G_{{\rm N},\bm k}
\Big]-(x\leftrightarrow z)\Big\}.
\label{eq:appB_c1_normal_explicit}
\end{align}
The remaining nonzero terms contain two anomalous propagators. Keeping all three placements of that pair in each of the two insertion terms gives
\begin{align}
c_1^{\rm A}(q_x;\Delta_{\rm SC},T)
=\frac{\ii J_K^2T}{32N}\sum_{\bm k,\omega_n}
\operatorname{Tr}\Big\{\Gamma_z^{(1)}\Big[
&\bar G_{{\rm A},\bm k+q_x}\Lambda_{\rm CDW}\bar G_{{\rm A},\bm k+q_x}
 \Gamma_x^{(0)}\bar G_{{\rm N},\bm k}
+\bar G_{{\rm A},\bm k+q_x}\Lambda_{\rm CDW}\bar G_{{\rm N},\bm k+q_x}
 \Gamma_x^{(0)}\bar G_{{\rm A},\bm k}\nonumber\\
+&\bar G_{{\rm N},\bm k+q_x}\Lambda_{\rm CDW}\bar G_{{\rm A},\bm k+q_x}
 \Gamma_x^{(0)}\bar G_{{\rm A},\bm k}
+\bar G_{{\rm A},\bm k+q_x}\Gamma_x^{(0)}\bar G_{{\rm A},\bm k}
 \Lambda_{\rm CDW}\bar G_{{\rm N},\bm k}\nonumber\\
+&\bar G_{{\rm A},\bm k+q_x}\Gamma_x^{(0)}\bar G_{{\rm N},\bm k}
 \Lambda_{\rm CDW}\bar G_{{\rm A},\bm k}
+\bar G_{{\rm N},\bm k+q_x}\Gamma_x^{(0)}\bar G_{{\rm A},\bm k}
 \Lambda_{\rm CDW}\bar G_{{\rm A},\bm k}
\Big]-(x\leftrightarrow z)\Big\}.
\label{eq:appB_c1_anomalous_explicit}
\end{align}

For numerical evaluation, we use the spectral representation
of the zero-CDW BdG Green function,
$\bar G_{\bm k}(\ii\omega_n)
=\sum_i |u_{i\bm k}\rangle\langle u_{i\bm k}|
/(\ii\omega_n-E_{i\bm k})$.
The normal and anomalous parts are obtained by applying
Eq.~\eqref{eq:appB_Nambu_split} to each spectral numerator.
Substituting these representations into
Eqs.~\eqref{eq:appB_c1_normal_explicit}
and~\eqref{eq:appB_c1_anomalous_explicit}
allows the Matsubara sums to be performed analytically using
\begin{equation}
T\sum_n\frac{1}
{(\ii\omega_n-E_1)(\ii\omega_n-E_2)(\ii\omega_n-E_3)}
=
\frac{f(E_1)}{(E_1-E_2)(E_1-E_3)}
+\frac{f(E_2)}{(E_2-E_1)(E_2-E_3)}
+\frac{f(E_3)}{(E_3-E_1)(E_3-E_2)}.
\label{eq:app_divided_differences}
\end{equation}
Coincident energies are evaluated by continuous limits.
This yields $c_1^{\rm N}$ and $c_1^{\rm A}$ directly from
the BdG eigenvalues and eigenvectors, without a Matsubara
cutoff or numerical differentiation.

\begin{figure}[!htbp]
\centering
\includegraphics[width=0.48\textwidth]{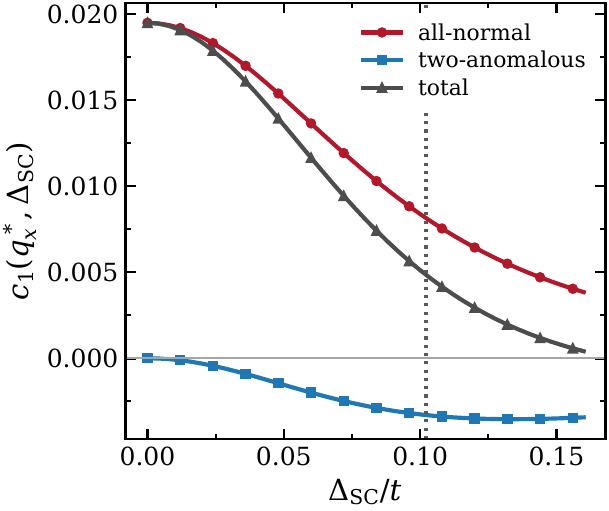}
\caption{Normal and anomalous propagation contributions to the strict weak-CDW conversion coefficient at $q_x^*/\pi=3/16$ and $T=0.04t$. The pairing gap is scanned as an external parameter. The dotted line marks the self-consistent coexistence gap $\Delta_{\rm SC}^{\rm phys}/t\simeq0.102$ at the same temperature.}
\label{fig:app_c1_paths}
\end{figure}

Figure~\ref{fig:app_c1_paths} evaluates these contributions at $q_x^*/\pi=3/16$ and $T=0.04t$, scanning the pairing gap as an external input. Pairing reduces the all-normal contribution, while the negative contribution from two anomalous propagators partially cancels it. At the reference gap $\Delta_{\rm SC}^{\rm phys}\simeq0.102t$, $c_1$ is reduced to about $25\%$ of its value
at $\Delta_{\rm SC}=0$. 
\FloatBarrier

\subsection{Complete finite-CDW response}
\label{app:c1_exact_resummation}

At finite CDW amplitude, the full response can instead
be obtained by exact block inversion.
Using the zero-CDW sector propagators $g_0$ and $g_1$
introduced in Appendix~\ref{app:dm_free_energy}, we retain
the sector--Nambu--spin basis of
Eq.~\eqref{eq:appA_folded_spinor}.
At each $(\bm k,\ii\omega_n)$,
\begin{equation}
\mathcal G^{-1}(\Delta_{\rm CDW})
=
\begin{pmatrix}
g_0^{-1}&-\Delta_{\rm CDW}\tau_z\\
-\Delta_{\rm CDW}\tau_z&g_1^{-1}
\end{pmatrix}
\Longrightarrow
\mathcal G(\Delta_{\rm CDW})
=
\begin{pmatrix}
\tilde g_0 & \Delta_{\rm CDW}\,\tilde g_0\tau_z g_1 \\[1mm]
\Delta_{\rm CDW}\,\tilde g_1\tau_z g_0 & \tilde g_1
\end{pmatrix},
\label{eq:appC_exact_blocks}
\end{equation}
where $\tilde g_0=[g_0^{-1}-\Delta_{\rm CDW}^2\tau_z g_1\tau_z]^{-1}$, $\tilde g_1=[g_1^{-1}-\Delta_{\rm CDW}^2\tau_z g_0\tau_z]^{-1}$, and $\tau_z$ abbreviates $\tau_z\otimes\sigma_0$.
The diagonal blocks are even in $\Delta_{\rm CDW}$,
while each off-diagonal block contains one explicit factor
of $\Delta_{\rm CDW}$ multiplying a function of
$\Delta_{\rm CDW}^2$.
Substituting these blocks into the mixed bubble gives
\begin{align}
\frac{\Pi_{ab}^{01}(q_x;\Delta_{\rm CDW})}
{\Delta_{\rm CDW}}
=-\frac{T}{8N}\sum_{\bm k,\omega_n}
\operatorname{tr}\Big\{
&\Sigma_a
\bigl[g_{0,\bm k}^{-1}
-\Delta_{\rm CDW}^2\tau_zg_{1,\bm k}\tau_z\bigr]^{-1}
\tau_zg_{1,\bm k}\Sigma_b
\bigl[g_{0,\bm k+q_x}^{-1}
-\Delta_{\rm CDW}^2\tau_zg_{1,\bm k+q_x}\tau_z\bigr]^{-1}
\nonumber\\
+&\Sigma_a
\bigl[g_{0,\bm k}^{-1}
-\Delta_{\rm CDW}^2\tau_zg_{1,\bm k}\tau_z\bigr]^{-1}
\Sigma_b
\bigl[g_{1,\bm k+q_x}^{-1}
-\Delta_{\rm CDW}^2\tau_zg_{0,\bm k+q_x}\tau_z\bigr]^{-1}
\tau_zg_{0,\bm k+q_x}
\nonumber\\
+&\Sigma_a
\bigl[g_{1,\bm k}^{-1}
-\Delta_{\rm CDW}^2\tau_zg_{0,\bm k}\tau_z\bigr]^{-1}
\Sigma_b
\bigl[g_{0,\bm k+q_x}^{-1}
-\Delta_{\rm CDW}^2\tau_zg_{1,\bm k+q_x}\tau_z\bigr]^{-1}
\tau_zg_{1,\bm k+q_x}
\nonumber\\
+&\Sigma_a
\bigl[g_{1,\bm k}^{-1}
-\Delta_{\rm CDW}^2\tau_zg_{0,\bm k}\tau_z\bigr]^{-1}
\tau_zg_{0,\bm k}\Sigma_b
\bigl[g_{1,\bm k+q_x}^{-1}
-\Delta_{\rm CDW}^2\tau_zg_{0,\bm k+q_x}\tau_z\bigr]^{-1}
\Big\}.
\label{eq:appC_exact_mixed_bubble}
\end{align}
The antisymmetric projection yields the complete sideband DM response. For nonzero CDW amplitude, factoring out one power of the field defines a normalized response,
\begin{align}
D_y^{(1)}(q_x;\Delta_{\rm CDW},\Delta_{\rm SC},T)
&=-\frac{\ii J_K^2}{4}
\left[
\Pi_{xz}^{01}(q_x;\Delta_{\rm CDW})
-\Pi_{zx}^{01}(q_x;\Delta_{\rm CDW})
\right]
\nonumber\\
&=\Delta_{\rm CDW}
\left\{
-\frac{\ii J_K^2}{4}
\left[
\frac{\Pi_{xz}^{01}(q_x;\Delta_{\rm CDW})}
{\Delta_{\rm CDW}}
-\frac{\Pi_{zx}^{01}(q_x;\Delta_{\rm CDW})}
{\Delta_{\rm CDW}}
\right]
\right\}
\nonumber\\
&\equiv\Delta_{\rm CDW}\,
c_{\rm eff}(q_x;\Delta_{\rm CDW}^2,\Delta_{\rm SC},T),
\nonumber\\
c_1(q_x;\Delta_{\rm SC},T)
&=\left.
\frac{\partial D_y^{(1)}}{\partial\Delta_{\rm CDW}}
\right|_{\Delta_{\rm CDW}=0}
=\lim_{\Delta_{\rm CDW}\to0}
\frac{
D_y^{(1)}(q_x;\Delta_{\rm CDW},\Delta_{\rm SC},T)}
{\Delta_{\rm CDW}}
=c_{\rm eff}(q_x;0,\Delta_{\rm SC},T).
\label{eq:appC_ceff_relation}
\end{align}
Here $c_{\rm eff}=D_y^{(1)}/\Delta_{\rm CDW}$ is the complete response per unit CDW amplitude, rather than a linear-expansion coefficient at finite amplitude. It approaches $c_1$ as $\Delta_{\rm CDW}\to0$. The expansion $c_{\rm eff}=c_1+c_3\Delta_{\rm CDW}^2+c_5\Delta_{\rm CDW}^4+\cdots$ makes explicit that Eq.~\eqref{eq:appC_exact_mixed_bubble} retains all odd powers of the CDW field in $D_y^{(1)}$. Numerically, the complete response is evaluated from the eigensystem of $\mathcal H_8$ using Eq.~\eqref{eq:main_D_band}; forming this ratio requires no additional approximation. Figure~\ref{fig:main_momentum_reversal}(a) compares the complete response with $D_{\rm lin}=\Delta_{\rm CDW}c_1$ at the same coexistence fields and tests whether the weak-CDW approximation reproduces the physical sign boundary.

To identify the contributions controlling the sign of this finite-CDW response, we apply the Nambu decomposition to the complete propagator $\mathcal G_{\bm k}=[\ii\omega_n-\mathcal H_8(\bm k;\Delta_{\rm SC},\Delta_{\rm CDW})]^{-1}$, with both fields at their coexistence values:
\begin{equation}
\mathcal G_{{\rm N/A},\bm k}
=\frac12\Big[\mathcal G_{\bm k}
\,\mathbin{\pm}\,
(\lambda_0\otimes\tau_z\otimes\sigma_0)\mathcal G_{\bm k}
(\lambda_0\otimes\tau_z\otimes\sigma_0)\Big],
\qquad
\mathcal G_{\bm k}=\mathcal G_{{\rm N},\bm k}+\mathcal G_{{\rm A},\bm k},
\label{eq:app_finite_Nambu_split}
\end{equation}
where the upper sign selects normal propagation and the lower sign anomalous propagation. Substituting into Eq.~\eqref{eq:appA_D_trace}, the mixed normal--anomalous terms vanish under the Nambu trace, giving
\begin{align}
D_y^{(1)}(q_x)
&=D_{\rm N}(q_x)+D_{\rm A}(q_x),
\label{eq:app_finite_D_sum}\\
D_{\rm N}(q_x)
&=\frac{\ii J_K^2T}{32N}\sum_{\bm k,\omega_n}
\operatorname{Tr}\Big[
\Gamma_z^{(1)}\mathcal G_{{\rm N},\bm k+q_x}
\Gamma_x^{(0)}\mathcal G_{{\rm N},\bm k}
-(x\leftrightarrow z)\Big],
\label{eq:app_finite_D_normal}\\
D_{\rm A}(q_x)
&=\frac{\ii J_K^2T}{32N}\sum_{\bm k,\omega_n}
\operatorname{Tr}\Big[
\Gamma_z^{(1)}\mathcal G_{{\rm A},\bm k+q_x}
\Gamma_x^{(0)}\mathcal G_{{\rm A},\bm k}
-(x\leftrightarrow z)\Big].
\label{eq:app_finite_D_anomalous}
\end{align}
These expressions retain the full CDW dependence and give the two contributions shown in Fig.~\ref{fig:main_momentum_reversal}(b). 

\subsection{Pairing insertions and spin vertices in Fig.~\ref{fig:main_sc_bubble}}
\label{app:sc_bubble_derivation}

We keep the CDW field fixed and choose the real SC amplitude
used in Eq.~\eqref{eq:appA_H8_explicit}.
A pairing insertion follows from
$\partial_{\Delta_{\rm SC}}\mathcal G
=-\mathcal G(\partial_{\Delta_{\rm SC}}\mathcal G^{-1})\mathcal G
=\mathcal G\Gamma_{\rm SC}\mathcal G$,
where $\Gamma_{\rm SC}=\partial_{\Delta_{\rm SC}}\mathcal H_8$.
Using the electron--hole blocks defined in
Eq.~\eqref{eq:appB_eh_blocks}, the zero-pairing
propagator and pairing vertex are
\begin{equation}
\left.\mathcal G\right|_{\Delta_{\rm SC}=0}
=\begin{pmatrix}g_e&0\\0&g_h\end{pmatrix},
\qquad
\Gamma_{\rm SC}
=\begin{pmatrix}0&\ii\sigma_y\\-\ii\sigma_y&0\end{pmatrix}.
\label{eq:app_pairing_Nambu_blocks}
\end{equation}
The pairing blocks contain an implicit $\lambda_0$.
Both $g_e$ and $g_h$ retain the finite CDW field and SOC.
The insertion identity gives
\begin{equation}
\left.
\frac{\partial\mathcal G}{\partial\Delta_{\rm SC}}
\right|_{\Delta_{\rm SC}=0}
=
\begin{pmatrix}
0&g_e(\ii\sigma_y)g_h\\
g_h(-\ii\sigma_y)g_e&0
\end{pmatrix}.
\label{eq:app_pairing_eh_connection}
\end{equation}
Thus one pairing insertion connects an electron segment
to a hole segment.
With momentum and frequency arguments suppressed,
the leading terms are
\begin{align}
F
&=\Delta_{\rm SC}g_e(\ii\sigma_y)g_h
+O(\Delta_{\rm SC}^{3}),
\nonumber\\
\bar F
&=\Delta_{\rm SC}g_h(-\ii\sigma_y)g_e
+O(\Delta_{\rm SC}^{3}),
\nonumber\\
G
&=g_e+\Delta_{\rm SC}^{2}
g_e(\ii\sigma_y)g_h(-\ii\sigma_y)g_e
+O(\Delta_{\rm SC}^{4}).
\label{eq:app_pairing_block_expansion}
\end{align}
The second-order correction to $G$ contains the sequence
$e\to h\to e$.
Taking this correction from either normal line of the
bubble gives Fig.~\ref{fig:main_sc_bubble}(b,c).
Taking the first-order anomalous block from each line
instead gives panel (d).
All three processes are of order $\Delta_{\rm SC}^{2}$.

The magnetic vertices remain Nambu diagonal:
\begin{equation}
\Gamma_a^{(\mu)}
=
\begin{pmatrix}
V_a^{(\mu)}&0\\
0&-[V_a^{(\mu)}]^T
\end{pmatrix},
\qquad
V_a^{(0)}=\lambda_0\otimes\sigma_a,
\qquad
V_a^{(1)}=\lambda_x\otimes\sigma_a.
\label{eq:app_pairing_spin_vertex_blocks}
\end{equation}
Their electron and hole blocks therefore enter with
opposite signs.
Multiplying the Nambu blocks in
Eq.~\eqref{eq:Pi_munu_main} gives
\begin{align}
\operatorname{Tr}\Big[
\Gamma_b^{(\nu)}\mathcal G_{\bm k+q_x}
\Gamma_a^{(\mu)}\mathcal G_{\bm k}
\Big]
=\operatorname{Tr}_{\lambda,\sigma}\Big[
&V_b^{(\nu)}G_{\bm k+q_x}V_a^{(\mu)}G_{\bm k}
+[V_b^{(\nu)}]^T G_{h,\bm k+q_x}[V_a^{(\mu)}]^T G_{h,\bm k} \nonumber\\
-&V_b^{(\nu)}F_{\bm k+q_x}[V_a^{(\mu)}]^T\bar F_{\bm k}
-[V_b^{(\nu)}]^T\bar F_{\bm k+q_x}V_a^{(\mu)}F_{\bm k}
\Big].
\label{eq:app_pairing_bubble_blocks}
\end{align}
All propagators carry the same Matsubara frequency.
The two normal terms have either two electron vertices or
two hole vertices. Each anomalous term has one hole vertex,
which supplies a minus sign.
Figure~\ref{fig:main_sc_bubble}(b--d) shows the leading
pairing contributions to these terms.

The same decomposition can be expressed in terms of
magnetic transition amplitudes.
We use the BdG eigenstates $|u_{m\bm k}\rangle$
introduced before Eq.~\eqref{eq:main_D_band},
evaluated at finite SC and CDW fields.
In the grouped electron--hole basis,
\begin{equation}
|u_{m\bm k}\rangle=
\begin{pmatrix}
u^{\rm e}_{m\bm k}\\
u^{\rm h}_{m\bm k}
\end{pmatrix}.
\label{eq:app_interference_vertex_blocks}
\end{equation}
The four-component columns $u^{\rm e}$ and $u^{\rm h}$
retain the folded-sector and spin indices.
The magnetic matrix element then separates as
\begin{align}
M_{a,mn}^{(\mu)}
&\equiv
\langle u_{m,\bm k+q_x}|\Gamma_a^{(\mu)}
|u_{n\bm k}\rangle
=A_{a,mn}^{(\mu)}-B_{a,mn}^{(\mu)},
\nonumber\\
A_{a,mn}^{(\mu)}
&=(u^{\rm e}_{m,\bm k+q_x})^\dagger
V_a^{(\mu)}u^{\rm e}_{n\bm k},
\nonumber\\
B_{a,mn}^{(\mu)}
&=(u^{\rm h}_{m,\bm k+q_x})^\dagger
[V_a^{(\mu)}]^T u^{\rm h}_{n\bm k}.
\label{eq:app_electron_hole_amplitudes}
\end{align}
The relative minus sign is the same hole-vertex sign
appearing in Eq.~\eqref{eq:app_pairing_bubble_blocks}.

Inserting the spectral representation of $\mathcal G$
into Eq.~\eqref{eq:Pi_munu_main} and performing the
frequency sum gives
\begin{equation}
\Pi_{ab}^{\mu\nu}(q_x)
=\frac{1}{8N}\sum_{\bm k,m,n}
\frac{f(E_{n\bm k})-f(E_{m,\bm k+q_x})}
{E_{m,\bm k+q_x}-E_{n\bm k}}
M_{a,mn}^{(\mu)}[M_{b,mn}^{(\nu)}]^*,
\label{eq:app_interference_spectral_bubble}
\end{equation}
where $m,n$ run over all eight BdG states, including
positive and negative energies. For a fixed pair of BdG states $(n,\bm k)$ and $(m,\bm k+q_x)$,
the product of magnetic matrix elements is
\begin{equation}
M_a^{(\mu)}[M_b^{(\nu)}]^*
=A_a^{(\mu)}[A_b^{(\nu)}]^*
+B_a^{(\mu)}[B_b^{(\nu)}]^*
-A_a^{(\mu)}[B_b^{(\nu)}]^*
-B_a^{(\mu)}[A_b^{(\nu)}]^*,
\label{eq:app_interference_amplitude_product}
\end{equation}
with indices suppressed.
The first two terms correspond to the normal terms
in Eq.~\eqref{eq:app_pairing_bubble_blocks},
while the last two correspond to its anomalous terms.
Indeed, the diagonal blocks of the spectral projector
$|u\rangle\langle u|$ are
$u^{\rm e}(u^{\rm e})^\dagger$ and
$u^{\rm h}(u^{\rm h})^\dagger$,
whereas the off-diagonal blocks are
$u^{\rm e}(u^{\rm h})^\dagger$ and
$u^{\rm h}(u^{\rm e})^\dagger$.
The anomalous bubble thus represents interference
between the electron and hole components of the
magnetic transition amplitudes, as in singlet
spin-response coherence factors~\cite{PlorinPotthoff2024}. Equations~\eqref{eq:app_pairing_bubble_blocks} and~\eqref{eq:app_interference_amplitude_product} give the same relative signs for the normal and anomalous terms.

\section{Self-consistent superconducting--CDW thermodynamics}
\label{app:microscopic_functional}
We derive the thermodynamic potential and coupled saddle
equations used to determine the SC and CDW amplitudes
entering the DM exchange. The quadratic expansion about
the normal state fixes the separate SC and CDW
instability temperatures.

\subsection{From the HS action to the thermodynamic determinant}

Integrating out the fermions in Eq.~\eqref{eq:appA_HS_action}, using the shorthand $\Delta\equiv\Delta_{\rm SC}$ and $\rho\equiv\Delta_{\rm CDW}$ throughout this appendix, gives
\begin{align}
\mathcal Z_{\rm stat}
&\propto\int d\Delta^*\,d\Delta\,d\rho\,\mathcal Z_{\rm el}(\Delta^*,\Delta,\rho),
\nonumber\\
\mathcal Z_{\rm el}(\Delta^*,\Delta,\rho)
&=\exp\!\left[-\beta N\left(\frac{|\Delta|^2}{U}+\frac{\rho^2}{g}\right)\right]
\int\mathcal D[\bar\Phi,\Phi]\,
\exp\!\left[\frac12\sum_{\bm k,n}
\bar\Phi_{\bm k n}\mathcal G^{-1}(\bm k,\ii\omega_n)\Phi_{\bm k n}\right]
\nonumber\\
&\propto\exp\!\left[-\beta N\left(\frac{|\Delta|^2}{U}+\frac{\rho^2}{g}\right)
+\frac12\operatorname{Tr}\ln[-\mathcal G^{-1}]\right]
\equiv e^{-S_{\rm eff}(\Delta^*,\Delta,\rho)}.
\label{eq:app_HS_quadratic_action}
\end{align}
The spinor, matrix order, and Nambu normalization are those fixed in Appendix~\ref{app:dm_free_energy}. The kernel and effective action are
\begin{align}
\mathcal G^{-1}
&=\ii\omega_n-\mathcal H_8(\bm k;\Delta,\rho)
,
\qquad \mathcal G_0^{-1}=\ii\omega_n-\mathcal H_N,
\nonumber\\
S_{\rm eff}(\Delta^*,\Delta,\rho)
&=\beta N\left(\frac{|\Delta|^2}{U}+\frac{\rho^2}{g}\right)
-\frac12\operatorname{Tr}\ln[-\mathcal G^{-1}].
\label{eq:app_Gamma_exact}
\end{align}
We now fix the global SC phase and take $\Delta$ real, so that $\mathcal G^{-1}=\mathcal G_0^{-1}-\Delta\Gamma_{\rm SC}-\rho\Lambda_{\rm CDW}$. The matrix $\mathcal H_8$ is the same one derived in Eq.~\eqref{eq:appA_background_kernel}. Differentiating its pairing and density blocks gives
\begin{equation}
\Gamma_{\rm SC}=\partial_\Delta\mathcal H_8
=-\lambda_0\otimes\tau_y\otimes\sigma_y,
\qquad
\Lambda_{\rm CDW}=\partial_\rho\mathcal H_8
=\lambda_x\otimes\tau_z\otimes\sigma_0.
\label{eq:app_order_vertices}
\end{equation}

\subsection{Full thermodynamic potential and coupled saddle equations}

At fixed static HS fields, let $\mathcal Z_{\rm el}(\Delta^*,\Delta,\rho)$ denote the fermionic partition function including the explicit HS cost. Its thermodynamic potential is
\begin{align}
\Omega(\Delta^*,\Delta,\rho)
&=-T\ln\mathcal Z_{\rm el}
=T S_{\rm eff}(\Delta^*,\Delta,\rho)
\nonumber\\
&=N\left(\frac{|\Delta|^2}{U}+\frac{\rho^2}{g}\right)
-\frac T2\operatorname{Tr}\ln[-\mathcal G^{-1}]
\nonumber\\
&=N\left(\frac{|\Delta|^2}{U}+\frac{\rho^2}{g}\right)
-\frac T2\sum_{\bm k,n}
\ln\!\left[
\prod_{m=1}^{4}
(E_{m\bm k}-\ii\omega_n)
(-E_{m\bm k}-\ii\omega_n)
\right]
\nonumber\\
&=N\left(\frac{|\Delta|^2}{U}+\frac{\rho^2}{g}\right)
-\frac T2\sum_{\bm k,n}\sum_{m=1}^{4}
\ln(\omega_n^2+E_{m\bm k}^2).
\label{eq:app_Omega_before_sum}
\end{align}
Here $E_{m\bm k}=E_{m\bm k}(\Delta,\rho)>0$
($m=1,\ldots,4$) are the four positive eigenvalues of
$\mathcal H_8(\bm k;\Delta,\rho)$ in
Eq.~\eqref{eq:appA_H8_explicit}.
Combining the positive- and negative-energy partners
$\pm E_{m\bm k}$ in the determinant gives
$\omega_n^2+E_{m\bm k}^2$, so only the four
positive-energy branches need to be summed. Additive terms independent of the SC and CDW order parameters are omitted from the thermodynamic potential. Differentiating the potential itself produces the energy derivative and the Matsubara kernel in one chain:
\begin{align}
0=\frac1N\frac{\partial\Omega}{\partial\phi_a}
&=\frac{2\phi_a}{g_a}
-\frac{T}{2N}\sum_{\bm k,n,m}
\frac{\partial}{\partial\phi_a}\ln(\omega_n^2+E_{m\bm k}^2)\nonumber\\
&=\frac{2\phi_a}{g_a}
-\frac1{2N}\sum_{\bm k,m}
\left[2E_{m\bm k}T\sum_n\frac1{\omega_n^2+E_{m\bm k}^2}\right]
\frac{\partial E_{m\bm k}}{\partial\phi_a}\nonumber\\
&=\frac{2\phi_a}{g_a}
-\frac1{2N}\sum_{\bm k,m}
\tanh\!\left(\frac{E_{m\bm k}}{2T}\right)
\frac{\partial E_{m\bm k}}{\partial\phi_a},
\label{eq:app_exact_saddle}
\end{align}
where $\phi_a\in\{\Delta,\rho\}$ and $g_a\in\{U,g\}$. The last step follows from the poles at $\pm E$, and $T\sum_n\frac1{\omega_n^2+E^2}
=\frac{1-2f(E)}{2E}=\frac1{2E}\tanh\frac E{2T}$. The energy derivatives are then fixed by Hellmann--Feynman, $\frac{\partial E_{m\bm k}}{\partial\phi_a}=\left\langle u_{m\bm k}\left|\frac{\partial\mathcal H_8}{\partial\phi_a}\right|u_{m\bm k}\right\rangle$.
Substituting the two order vertices gives the coupled equations explicitly:
\begin{align}
\frac{2\Delta}{U}
&=\frac1{2N}\sum_{\bm k,m}\tanh\frac{E_{m\bm k}}{2T}
\langle u_{m\bm k}|\Gamma_{\rm SC}|u_{m\bm k}\rangle,\\
\frac{2\rho}{g}
&=\frac1{2N}\sum_{\bm k,m}\tanh\frac{E_{m\bm k}}{2T}
\langle u_{m\bm k}|\Lambda_{\rm CDW}|u_{m\bm k}\rangle.
\end{align}
The same Matsubara kernel now evaluates the potential above: its energy derivative is $2ET\sum_n(\omega_n^2+E^2)^{-1}=\tanh(E/2T)$, so integration in $E$ gives $T\sum_n\ln(\omega_n^2+E^2)=2T\ln[2\cosh(E/2T)]+C(T)$. Thus the potential used for the full amplitude minimization is
\begin{equation}
\frac{\Omega(\Delta,\rho;T)}{N}
=\frac{|\Delta|^2}{U}+\frac{\rho^2}{g}
-\frac TN\sum_{\bm k,m}
\ln\!\left[2\cosh\!\left(\frac{E_{m\bm k}}{2T}\right)\right]
.
\label{eq:app_Omega_eigs}
\end{equation}
The integration constant $C(T)$ is independent of the order parameters and has been omitted.

The normal-CDW reference is obtained by minimizing
Eq.~\eqref{eq:app_Omega_eigs} with $\Delta=0$, while the
coexistence state allows both amplitudes to vary.
We use $U=2.19t$ and $g=6.22t$.
Expanding about the normal state gives
\begin{equation}
\frac{\Omega-\Omega_N}{N}
=r_{\rm SC}|\Delta|^2+r_{\rm CDW}\rho^2
+O\!\left((|\Delta|^2+\rho^2)^2\right).
\end{equation}
With $\mathcal H_N(\bm k)\equiv\mathcal H_8(\bm k;0,0)$ the normal-state Hamiltonian and $\mathcal G_0=(\ii\omega_n-\mathcal H_N)^{-1}$, the quadratic coefficients follow from the second-order expansion of the fermionic determinant:
\begin{align}
r_{\rm SC}
&=\frac1U+\frac{T}{4N}\sum_{\bm k,n}
\operatorname{Tr}[(\mathcal G_0\Gamma_{\rm SC})^2]
=\frac1U-\chi_{\rm SC},
&
\chi_{\rm SC}
&=-\frac{T}{4N}\sum_{\bm k,n}
\operatorname{Tr}[(\mathcal G_0\Gamma_{\rm SC})^2],
\\
r_{\rm CDW}
&=\frac1g+\frac{T}{4N}\sum_{\bm k,n}
\operatorname{Tr}[(\mathcal G_0\Lambda_{\rm CDW})^2]
=\frac1g-\frac12\chi_{\rm CDW}(\bm Q_c;0),
&
\chi_{\rm CDW}(\bm Q_c;0)
&=-\frac{T}{2N}\sum_{\bm k,n}
\operatorname{Tr}[(\mathcal G_0\Lambda_{\rm CDW})^2].
\label{eq:app_K_exact}
\end{align}
The normal-state conditions $r_{\rm SC}(T_{\rm SC}^{(0)})=0$
and $r_{\rm CDW}(T_{\rm CDW}^{(0)})=0$ give
$T_{\rm SC}^{(0)}=0.08t$ and $T_{\rm CDW}^{(0)}=0.20t$,
respectively. Within the CDW phase, superconductivity sets in
continuously when the curvature of $\Omega$ in the pairing
direction vanishes,
$\left.\partial_\Delta^2\Omega\right|_{\Delta=0,\,
\rho=\Delta_{\rm CDW}^{N}(T)}=0$.
We check that the coexistence solution has a lower grand potential
than the pure-SC, pure-CDW, and normal solutions at the same
temperature and chemical potential.

\FloatBarrier

\clearpage
\twocolumngrid

\bibliographystyle{apsrev4-2}
\bibliography{references}

\end{document}